\documentclass{aa}

\usepackage{linenoaa}
\usepackage{graphicx}
\usepackage{txfonts}
\usepackage{microtype}
\usepackage{multirow}
\usepackage{xcolor}
\usepackage[hidelinks]{hyperref}
\hypersetup{
  pdftitle={Testing the Gaia DR3 and DR4 celestial reference frame at bright and faint magnitudes with radio astrometry},
  pdfauthor={Qi Xu, Shilong Liao, Qiqi Wu, Ye Ding, Keyu Zhu, Shangyu Wen, Zhaoxiang Qi}
}

\begin{document}

\title{Testing the Gaia DR3 and DR4 celestial reference frame\\
  at bright and faint magnitudes with radio astrometry}
\titlerunning{Testing the Gaia DR3 and DR4 celestial reference frame}
\authorrunning{Q. Xu et al.}

\author{Qi Xu\inst{1,2}\email{qixu@shao.ac.cn}
  \and Shilong Liao\inst{1,2}\corrauth{shilongliao@shao.ac.cn}
  \and Qiqi Wu\inst{1}\email{wuqiqi@shao.ac.cn}
  \and Ye Ding\inst{1,2}\email{yeding@shao.ac.cn}
  \and Keyu Zhu\inst{1,2}\email{zhukeyu@shao.ac.cn}
  \and Shangyu Wen\inst{1,2}\email{shangyuwen@shao.ac.cn}
  \and Zhaoxiang Qi\inst{1,2}\email{zxqi@shao.ac.cn}}

\institute{Shanghai Astronomical Observatory, Chinese Academy of Sciences, Shanghai 200030, China
  \and University of Chinese Academy of Sciences, Beijing 100049, China}
\date{}

\abstract
  {Gaia’s reference frame is defined primarily by faint quasar-like sources. Calibration differences between observing modes may cause its orientation and spin to vary with magnitude.}
  {We compare the bright and faint reference frames in Gaia Data Releases 3 and 4 (DR3 and DR4), testing whether the positive $Y$ spin reported for bright DR3 stars persists in DR4.}
  {We checked published astrometry for 86 radio stars with \(G<13\), reconstructing absolute positions and covariance matrices where necessary. Orientation, spin, and their magnitude dependence were fitted jointly without an external spin prior. At faint magnitudes, the orientation was determined relative to the S/X-band catalog of the third realization of the International Celestial Reference Frame (ICRF3 S/X), and the spin was inferred from the proper motions of 1.6 million quasar-like sources.}
  {For the 66 common radio stars, the fitted orientation offset at J2016.0 decreases from 0.29 to 0.18~mas and the spin amplitude from 59.7 to 19.5~$\mu\mathrm{as}\,\mathrm{yr}^{-1}$ between DR3 and DR4. In both the common and independently selected samples, $\omega_Y$ is positive in DR3 and consistent with zero in DR4. At faint magnitudes, the Gaia DR4 frame is aligned with ICRF3 S/X within the uncertainties at J2017.5. The orientation shows no significant magnitude dependence in either release and a weaker apparent color dependence in DR4. The global spin amplitude decreases from 3.85 in DR3 to 0.27~$\mu\mathrm{as}\,\mathrm{yr}^{-1}$ in DR4. Despite this reduction, the magnitude trend in $\omega_X$ weakens and reverses sign but remains significant. No DR4 spin component shows a significant color trend.}
  {At both bright and faint magnitudes, DR4 yields smaller fitted orientation offsets and spin amplitudes than DR3. Studies of large-scale stellar motions nevertheless require constraints on frame spin appropriate to the magnitude range of the stellar sample.}

\maketitle
\nolinenumbers
\raggedbottom

\section{Introduction}\label{sec:introduction}

The detection of large-scale stellar motions, such as the tilting of the Galactic disk, requires a celestial reference frame with a well-constrained spin. \citet{Perryman2014} estimated that Gaia observations of quasi-stellar objects (QSOs) could constrain each component of the global frame spin to better than $1~\mu\mathrm{as}\,\mathrm{yr}^{-1}$, well below the disk tilting rate of $\sim30~\mu\mathrm{as}\,\mathrm{yr}^{-1}$ considered in their study. Gaia determines the orientation of its reference frame from the optical counterparts of sources in the third realization of the International Celestial Reference Frame (ICRF3) \citep{Charlot2020} and constrains its spin using the proper motions of quasars \citep{GaiaCRF3,GaiaDR4DocAstrometry}. Since most QSOs are faint, applying these constraints to bright stars requires a consistent reference frame across magnitudes. Residual differences in the calibration of the observing modes used on either side of $G\simeq13$ can introduce magnitude-dependent systematic errors in positions and proper motions \citep{Lindegren2020}. The longer observing interval and revised astrometric calibration of Gaia Data Release~4 (DR4) \citep{Hernandez2026Astrometry} allow a new test of this consistency.

\citet{Lindegren2018} detected a residual spin of the bright stellar frame in Gaia Data Release~2 (DR2). In Gaia Early Data Release~3 (EDR3), \citet{CantatGaudinBrandt2021} compared bright and faint stars in binaries and open clusters and found a proper-motion bias reaching $80~\mu\mathrm{as}\,\mathrm{yr}^{-1}$ at $11<G<13$. These comparisons constrain relative spin. Very long baseline interferometry (VLBI) of radio stars also provides positions tied to the radio frame, allowing a joint determination of orientation and spin \citep{Lindegren2020}.

Using this approach, \citet{Lunz2024} and \citet{Zhang2025} both found a positive $Y$ component of the spin of the bright Gaia frame relative to the radio frame in EDR3 and Gaia Data Release~3 (DR3), respectively. Establishing whether this spin persists in DR4 is important because frame rotation can mimic large-scale stellar motions. \citet{Zhang2025} also reported a possible magnitude dependence of the orientation of the bright Gaia DR3 frame, adopting the magnitude-dependent spin estimated from binaries and open clusters by \citet{CantatGaudinBrandt2021}.

The inferred orientation and spin can be sensitive to the selection of radio stars \citep{Lunz2024,Zhang2024}. Some absolute positions in previous compilations differ from those implied by the originally published relative offsets. Such discrepancies can inflate the residuals and lead to the rejection of otherwise useful stars. Published position uncertainties do not always include the contribution from the calibrator coordinates. Neglecting this contribution may lead to an overestimation of the statistical weights assigned to the corresponding radio positions.

Our initial DR3 sample comprises 86 radio stars with $G<13$, compared with 64 in \citet{Zhang2025}, and includes recent VLBI measurements \citep{Dzib2026,Zhang2026}. We checked the compiled astrometry against the original publications and reconstructed absolute positions and their covariance matrices where necessary. The expanded sample allows the magnitude dependence of orientation and spin to be fitted jointly without an external prior on the spin.

At faint magnitudes, the optical counterparts of ICRF3 S/X sources provide a direct measure of the alignment of the Gaia Celestial Reference Frame in DR3 (\mbox{Gaia-CRF3}) and DR4 (\mbox{Gaia-CRF4}) with the radio frame. The uncertainty in the global orientation of Gaia-CRF3 relative to ICRF3 S/X was about $7~\mu\mathrm{as}$ per axis \citep{GaiaCRF3}. A global solution can mask systematic differences in orientation between samples of QSOs selected by magnitude or color. For Gaia DR2, \citet[Sect.~3.4 and Fig.~10]{Liu2020} found that the fitted orientation relative to ICRF3 S/X remained stable as they varied the faint magnitude limit of the sample. Asymmetries in Gaia's point-spread function can introduce color-dependent position biases if the chromatic response is imperfectly calibrated \citep[Sect.~2.3]{Lindegren2021Astrometry}. The dependence of each orientation component on magnitude and color therefore tests how uniformly the Gaia frame is aligned with ICRF3 S/X in DR3 and DR4.

Despite the close global alignment of Gaia-CRF3 with ICRF3 S/X, the median optical--radio separation of the 3142 common sources was $0.516$~mas \citep{GaiaCRF3}. Extended radio structure can contribute to these offsets \citep{Xu2021Structure}. As positional uncertainties decrease, smaller angular separations can become statistically significant \citep{Liu2020,Xu2021Structure}. A comparison of DR3 and DR4 must therefore distinguish changes in angular separation from changes in statistical significance. Coherent patterns in the offsets across the sky may indicate systematic differences between the two frames.

While optical--radio position differences constrain the orientation of the faint Gaia frame, the apparent proper motions of QSOs provide a measure of its spin. For Gaia-CRF2, \citet{Liao2021CRF2} found that $\omega_X$ and $\omega_Y$ were positive for redder QSOs and negative for bluer QSOs. Among EDR3 QSOs with five-parameter solutions, the $X$ component varied with color and increased toward fainter magnitudes \citep{Liao2021EDR3}. Even a small global spin can mask appreciable rotation over a narrow range of magnitudes or colors. For studies of stellar kinematics, it is therefore important to establish whether any reduction in global spin from DR3 to DR4 is accompanied by weaker magnitude and color trends.

This study compares the orientation and spin of the Gaia celestial reference frame in DR3 and DR4 using radio stars at bright magnitudes and QSO-like sources at faint magnitudes. For each release, the magnitude dependence of both quantities is examined separately for the two samples. The color dependence of both orientation and spin is further investigated for the QSO-like sources.

Section~\ref{sec:data} describes the stellar and extragalactic samples and the treatment of the radio astrometry. In Sect.~\ref{sec:bright-frame}, we compare the orientation and spin of the bright Gaia frame in DR3 and DR4 using independently selected samples of radio stars. Repeating the fits with the stars retained in both releases allows an assessment of the sensitivity of the comparison to sample selection. For the faint Gaia frame, Section~\ref{sec:faint-frame} presents estimates of the orientation and spin of Gaia-CRF4 and compares them with those of Gaia-CRF3, both globally and as functions of magnitude and color. It also examines optical--radio position offsets and the role of additional Gaia-CRF4 counterparts in the frame connection. The conclusions are summarized in Sect.~\ref{sec:conclusions}.

\section{Data}\label{sec:data}
At bright magnitudes, the Gaia DR3 and DR4 astrometry of each radio star is compared with the available published radio measurements of position, proper motion, and parallax. When the epochs differ, the Gaia position is propagated to the radio epoch assuming uniform rectilinear motion relative to the Solar System barycenter. These data constrain the orientation and spin of the bright Gaia celestial reference frame in each release. At faint magnitudes, the optical--radio position offsets of sources common to Gaia and ICRF3 constrain the orientation of the Gaia frame. The astrometric reference epochs are J2016.0 for Gaia DR3 and J2017.5 for Gaia DR4, both in barycentric coordinate time (TCB). The ICRF3 S/X catalog gives positions of the QSO-like sources at epoch J2015.0 \citep{Charlot2020}.

\subsection{Radio stars}
The bright-star sample comprises 86 radio stars with published radio astrometry and Gaia DR3 mean magnitudes $G<13$. All 86 stars enter the initial DR3 fit and have DR4 counterparts with $G<13$. Three lack inputs required for the DR4 fit, leaving 83 sources. The 62 DR3 stars and 60 DR4 stars with absolute radio positions contribute 80 and 78 position measurements, respectively. In each release, 15 stars have positions at multiple epochs. Figure~\ref{fig:radio-sky} in Appendix~\ref{app:radio-sky} shows where these stars lie on the sky and identifies the targets rejected in each release.

\subsubsection{Radio data}

The radio data range from a single position or proper motion to a full five-parameter astrometric solution. We checked the compiled radio astrometry against the original observations to select the measurements for the frame fits. Each measurement enters the fit only once. Radio positions are compared with the Gaia predictions at the corresponding observing or reference epochs.

Most positions are tied to ICRF3 S/X \citep{Charlot2020}. The absolute positions were verified by checking the origins of the reported offsets and the adopted calibrator coordinates. Reconstructing the position of \object{S~Crt} from the maser observations allowed us to retain this previously rejected star \citep{Lindegren2020,Lindegren2020Corr,Zhang2025}.

Where necessary, covariance matrices were reconstructed to determine the measurement weights. These matrices account for the propagated uncertainties in the calibrator positions and retain the available correlations among position, parallax, and proper motion. For binaries and stars with circumstellar masers, motion of the radio source relative to the optical photocenter can mimic frame spin. The radio measurements were therefore checked to establish how closely they trace the position and motion of the optical photocenter.

Appendix~\ref{app:catalog} describes the reprocessing of the radio astrometry and the treatment of individual stars. The full version of Table~\ref{tab:stars} lists the adopted measurements and their sources.

\subsubsection{Gaia data}
The optical astrometric data were obtained from the Gaia DR3 and DR4 catalogs \citep{GaiaMission2016,GaiaDR3Summary,GaiaDR4Summary}. DR3 retains the EDR3 astrometric solution \citep{Lindegren2021Astrometry}. The DR4 astrometric parameters were taken from the consolidated \texttt{gaia\_source} table \citep{Hernandez2026Astrometry}. For both releases, we require a complete set of five astrometric parameters (position, parallax, and proper motion) and their associated covariance matrix, irrespective of the type of astrometric solution. The source-specific corrections to the DR3 parallax zero point follow \citet{Groenewegen2021}, \citet{Lindegren2021}, and \citet{Ding2024}. The DR4 fit requires a valid parallax bias estimate \citep{Lindegren2026Bias}. The value in the \texttt{tentative\_parallax\_bias} field is subtracted from the catalog parallax. The $G<13$ cut in each fit uses the mean $G$ magnitude from the corresponding Gaia release.

Of the 86 DR3 stars, 80 retain their source identifiers in DR4. For each of the other six, we use the DR4 identifier of the unique counterpart flagged as \texttt{probable\_match = True} in \texttt{dr3\_neighbourhood}. \object{HD~283641} and \object{V918~Per} lack DR4 parallax-bias estimates, and the DR4 \texttt{gaia\_source} table provides neither a parallax nor proper motions for \object{CoKu~HP~Tau~G2}. These three sources are therefore excluded from the initial DR4 fit. Among the 83 DR4 sources, 74 have standard astrometric solutions, six have two-body orbital solutions, and three have multiple-orbit solutions. For the nine stars with orbital solutions, we use the marginal covariance matrix of the five astrometric parameters.

\subsection{QSO-like sources}\label{sec:qso-data}

The optical counterparts of ICRF3 S/X sources in Gaia-CRF3 \citep{GaiaCRF3} and Gaia-CRF4 provide the two samples for the orientation fits. \citet[Sect.~4.4.8]{GaiaDR4DocAstrometry} describe the selection of sources for Gaia-CRF4. The ICRF3 counterparts were identified using the \texttt{gaia\_crf4} and \texttt{gaia\_crf4\_external\_names} tables. Of the 3425 ICRF3 counterparts in Gaia-CRF4, 3384 have S/X positions, including 268 defining sources. The median DR4 magnitude of the 3384 sources is $G=19.063$. Matching the ICRF names and DR3 source identifiers to the 3142 published Gaia-CRF3 S/X counterparts yields 3094 common sources. The remaining 290 Gaia-CRF4 and 48 Gaia-CRF3 counterparts appear respectively in their own counterpart samples with ICRF3 S/X.

\section{Determining the orientation and spin of the bright celestial reference frame}\label{sec:bright-frame}

At each radio observing epoch, the offset between the measured radio position and the position predicted from Gaia astrometry constrains the relative orientation of the two frames. Because these epochs differ across the sample, the position offsets also help constrain the rate of change of the orientation, while differences between the radio and Gaia proper motions constrain this relative spin directly. As in the DR2 analysis of \citet{Lindegren2020} and the DR3 analysis of \citet{Zhang2025}, we jointly fit the orientation $\boldsymbol\epsilon_0$ at J2016.0 and the spin $\boldsymbol\omega$ for each release using the six-parameter rotation model in Appendix~\ref{app:bright-model}.

\begin{table*}
\caption{Bright celestial reference frame orientation and spin at J2016.0.}
\label{tab:bright}
\centering
\small
\begin{tabular}{@{}lllll@{}}
\hline\hline
Parameter & \multicolumn{2}{l}{Independent Selection} & \multicolumn{2}{l@{}}{Fixed Common Stars} \\
 & DR3, 68 & DR4, 71 & DR3, 66 & DR4, 66 \\
\hline
$\epsilon_X$ ($\mu\mathrm{as}$) & $+73.4\pm125.5$ & $-109.0\pm112.8$ & $+58.5\pm128.9$ & $-59.6\pm110.9$ \\
$\epsilon_Y$ ($\mu\mathrm{as}$) & $+164.9\pm149.1$ & $+56.7\pm128.9$ & $+190.8\pm151.8$ & $+4.1\pm130.0$ \\
$\epsilon_Z$ ($\mu\mathrm{as}$) & $+232.4\pm108.1$ & $+177.1\pm91.2$ & $+212.7\pm110.5$ & $+171.9\pm87.0$ \\
$\omega_X$ ($\mu\mathrm{as}\,\mathrm{yr}^{-1}$) & $+20.3\pm17.2$ & $+9.1\pm12.0$ & $+20.7\pm17.5$ & $+8.9\pm11.6$ \\
$\omega_Y$ ($\mu\mathrm{as}\,\mathrm{yr}^{-1}$) & $+55.7\pm21.6$ & $-7.2\pm12.7$ & $+54.3\pm21.9$ & $-7.6\pm12.3$ \\
$\omega_Z$ ($\mu\mathrm{as}\,\mathrm{yr}^{-1}$) & $-15.2\pm17.8$ & $-14.4\pm11.6$ & $-13.5\pm18.1$ & $-15.6\pm11.1$ \\
\hline
\end{tabular}
\tablefoot{The quoted $1\sigma$ uncertainties are the formal standard errors multiplied by $s_\nu=\sqrt{Q/(n-6)}$. The scale factors for the four columns are 2.388, 2.434, 2.399, and 2.296 from left to right. Position and proper-motion differences are defined as radio minus Gaia, with the Gaia position evaluated at each radio epoch. Both fixed-sample columns use the same 66 stars.}
\end{table*}

\subsection{Fitting procedure and uncertainty estimation}

At each radio observing epoch, the expected values of the measured quantities are calculated from the Gaia astrometric parameters. For positions that include annual parallax, the prediction uses the Earth's barycentric displacement from DE440 \citep{Park2021} and includes the R\o mer light-time term. When a radio position is reported relative to the Solar System barycenter, its right ascension and declination are compared directly with the Gaia coordinates propagated to the same epoch. When the time scale of a published radio epoch is unspecified, its numerical value is treated as a Julian epoch in TCB. A published constant systemic proper motion can enter directly when its reference epoch is unknown. Each star contributes only the measured quantities, giving 355 scalar radio constraints in the initial DR3 fit and 344 in DR4.

For star $i$, $Q_i$ is the covariance-weighted sum of squared residuals for its $n_i$ radio measurements. Following the iterative radio-star fits of \citet{Lindegren2020}, \citet{Lunz2023,Lunz2024}, and \citet{Zhang2025}, we remove the star with the largest discrepancy per radio measurement, $Q_i/n_i$, and refit the orientation and spin parameters. Here $k$ denotes the number of stars removed. The procedure is applied independently to each release. The adopted solution corresponds to the smallest $k$ for which the fit remains stable over the next four removals. Appendix~\ref{app:radio-rejection} gives the criteria and the rationale for this choice. Repeating the fits with only the stars retained in both releases tests the sensitivity of the comparison to changes in sample membership.

Summing over the retained stars gives the total discrepancy $Q=\sum_i Q_i$, the number of scalar radio measurements $n=\sum_i n_i$, and the discrepancy per measurement $Q/n$. With $\nu=n-6$ residual degrees of freedom, the reduced $\chi^2$ is $Q/\nu$. In both releases, the residual scatter exceeds that expected from the adopted measurement covariances. To account for this excess scatter, the formal standard errors in each fit are multiplied by $s_\nu=\sqrt{Q/\nu}$. Table~\ref{tab:bright} lists the scaled errors and the corresponding scale factors.

\subsection{The result of Gaia DR3}

The initial DR3 fit for orientation and spin includes all 86 candidates. After each rejection, both quantities are refitted to the remaining stars (Fig.~\ref{fig:dr3-iter}). $Q/n$ falls from 200.24 to 5.585 after 18 rejections. The first star rejected is \object{EI~Eri} in DR3. The first stable solution retains 68 stars, including 49 with absolute radio positions. Their 288 scalar radio measurements give a reduced $\chi^2$ of 5.704.

Table~\ref{tab:bright} gives all six components and their residual-scaled standard errors for the 68-star DR3 solution. All three DR3 orientation components are positive at J2016.0, with the largest offset along $Z$. After residual scaling, $\epsilon_Z$ lies $2.15\sigma$ above zero, while $\epsilon_X$ and $\epsilon_Y$ lie $0.58\sigma$ and $1.11\sigma$ above zero, respectively. The spin has magnitude 61.2~$\mu\mathrm{as}\,\mathrm{yr}^{-1}$, with the largest contribution from $\omega_Y=+55.7\pm21.6~\mu\mathrm{as}\,\mathrm{yr}^{-1}$ lying $2.57\sigma$ above zero after residual scaling. Neither $\omega_X$ nor $\omega_Z$ differs from zero by more than two scaled standard errors. At the component-wise $2\sigma$ level, using residual-scaled uncertainties, the bright Gaia DR3 frame exhibits both a significant orientation offset at J2016.0 and a significant spin relative to the radio reference frame.

Our initial DR3 sample contains 86 stars, compared with 64 in \citet{Zhang2025}, and includes updated radio astrometry for stars in Orion \citep{Dzib2026}. A direct comparison between previously published DR3 solutions and our DR4 solution could be affected by differences in the radio data and their treatment. To provide a consistent basis for comparison with DR4, we therefore re-estimated the orientation and spin of the bright DR3 frame using the updated radio astrometry and the same weighting scheme and rejection criteria as for DR4.

\begin{figure}
\centering
\includegraphics[width=\linewidth]{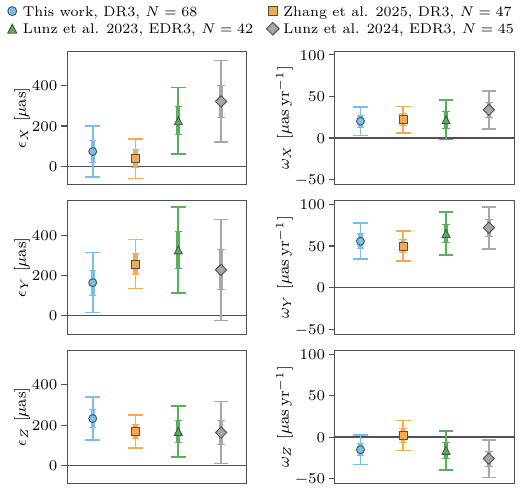}
\caption{Radio-star determinations of the orientation and spin of the bright Gaia frame in DR3 and EDR3. The left column shows orientation at J2016.0 and the right column shows spin. The rows correspond to $X$, $Y$, and $Z$ from top to bottom. In each panel, from left to right, blue circles show our DR3 solution, orange squares the DR3 solution of \citet[Table~1]{Zhang2025}, green triangles the EDR3 solution of \citet[Table~E.4]{Lunz2023}, and gray diamonds the EDR3 solution of \citet[Table~5]{Lunz2024}. Thick bars denote formal $1\sigma$ uncertainties and thin bars denote residual-scaled uncertainties. For our 68-star DR3 solution, the thin blue bars show the uncertainties in Table~\ref{tab:bright}, with $s_\nu=2.388$. The scaled errors for Zhang et al. are taken from their Table~1. For the two EDR3 solutions the formal errors are multiplied by $\sqrt{5.58}$ and $\sqrt{6.43}$, respectively, using the published values of $Q/n$.}\label{fig:lit}
\end{figure}

Figure~\ref{fig:lit} compares our DR3 solution with the 47-star DR3 solution of \citet[Table~1]{Zhang2025} and the 42- and 45-star EDR3 solutions of \citet[Table~E.4]{Lunz2023} and \citet[Table~5]{Lunz2024}, respectively. With residual-scaled uncertainties, our $1\sigma$ intervals overlap those of all three published solutions for all six components. With formal uncertainties, the only non-overlapping intervals are those for $\omega_Z$ in the DR3 comparison and for $\epsilon_X$ in both EDR3 comparisons and $\epsilon_Y$ in the comparison with \citet{Lunz2023}. Differences in the stars retained, the weights assigned to their radio measurements, and the treatment of binary motion may contribute to these shifts.

\subsection{The result of Gaia DR4}

The DR4 fit for orientation and spin starts with all 83 candidates and follows the same iterative rejection procedure as the DR3 fit (Fig.~\ref{fig:dr4-iter}). $Q/n$ falls from 123.05 to 5.807 after 12 rejections. The first star rejected is \object{W~40~IRS~5} in DR4. The first stable DR4 solution retains 71 stars, including 52 with absolute radio positions. Their 298 scalar radio measurements give a reduced $\chi^2$ of 5.926.

For the 71-star DR4 solution in Table~\ref{tab:bright}, the largest orientation component at J2016.0, $\epsilon_Z$, lies $1.94$ residual-scaled standard errors above zero. The fitted spin has magnitude 18.5~$\mu\mathrm{as}\,\mathrm{yr}^{-1}$. The $Y$ spin lies $0.57$ residual-scaled standard errors below zero. The largest spin component in absolute value, $\omega_Z$, lies $1.24$ scaled standard errors below zero. By the same component-wise $2\sigma$ criterion, the bright DR4 frame shows no significant orientation offset at J2016.0 or spin relative to the radio frame after residual scaling.

\subsection{Comparison of the DR3 and DR4 results}

For both sample selections in Table~\ref{tab:bright}, the DR4 estimates of $\epsilon_Y$, $\epsilon_Z$, $\omega_X$, and $\omega_Y$ lie closer to zero than their DR3 counterparts. In both selections, $\epsilon_X$ changes sign and increases in absolute value. The absolute value of $\omega_Z$ decreases slightly in the independent fits and increases slightly for the common stars.

For the independently selected samples, the orientation amplitude at J2016.0 decreases from 294.2 to 215.5~$\mu\mathrm{as}$ and the spin amplitude from 61.2 to 18.5~$\mu\mathrm{as}\,\mathrm{yr}^{-1}$ between DR3 and DR4. All six formal standard errors are smaller in DR4. After residual scaling, the DR4 spin uncertainties are 30--41\% smaller and the orientation uncertainties 10--16\% smaller than in DR3. The orientation offset remains smaller in DR4 when propagated to J2017.5, with amplitudes of 341.2~$\mu\mathrm{as}$ in DR3 and 188.1~$\mu\mathrm{as}$ in DR4.

The fits to the 66 stars retained in both solutions, including 48 with absolute radio positions, allow a comparison at fixed sample membership. At J2016.0, the fitted orientation amplitude decreases from 291.7~$\mu\mathrm{as}$ in DR3 to 182.0~$\mu\mathrm{as}$ in DR4, and the spin amplitude decreases from 59.7 to 19.5~$\mu\mathrm{as}\,\mathrm{yr}^{-1}$. The largest change in spin is in $\omega_Y$, which reverses sign from $+54.3$ in DR3 to $-7.6~\mu\mathrm{as}\,\mathrm{yr}^{-1}$ in DR4. For these stars, both formal and residual-scaled standard errors are smaller in DR4 for all six components. The DR4 estimate of $\omega_Y$ lies $0.62\sigma$ below zero for the common stars, compared with $0.57\sigma$ for the 71-star fit, using residual-scaled uncertainties.

For both sample selections, the uncertainties decrease by a larger fraction from DR3 to DR4 for spin than for orientation. A similar pattern was found by \citet{Lunz2023} when comparing Gaia DR2 and EDR3. The longer observing interval of Gaia DR4 is expected to yield a greater improvement in the precision of proper motions than of positions at the mean observing epoch \citep{Hernandez2026Astrometry}. This may partly explain the greater improvement in the determination of spin, while uncertainties in the absolute VLBI positions may limit the improvement in orientation \citep{Lindegren2020}. In phase-referenced VLBI, for example, a constant error in the adopted position of a stable calibrator affects the absolute stellar position but cancels to first order in the proper motion derived from observations relative to the same calibrator \citep{Lindegren2020}.

\begin{figure}
\centering
\includegraphics[width=\linewidth]{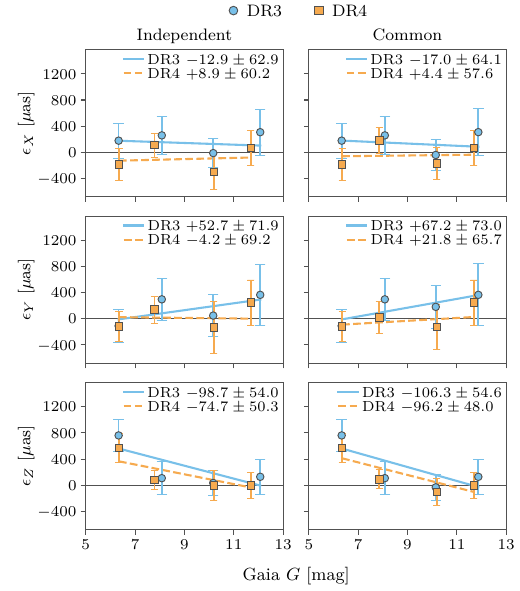}
\caption{Bright-frame orientation at J2016.0 TCB as a function of magnitude $G$. The rows show the $X$, $Y$, and $Z$ components from top to bottom. The left column uses the 68 stars retained in DR3 and the 71 in DR4. The right column uses the 66 stars in common. Each release supplies its own mean $G$ magnitudes for binning and fitting. Blue DR3 circles and orange DR4 squares show the orientation from each bin's six-parameter rotation fit at its median $G$. The solid DR3 and dashed DR4 lines are fits to the individual stellar measurements. Slopes are in $\mu\mathrm{as}\,\mathrm{mag}^{-1}$. Error bars and slope uncertainties are residual-scaled $1\sigma$ standard errors from the bin and full-sample fits, respectively.}\label{fig:bright-orientation-g}
\end{figure}

The fits discussed so far assume that the orientation and spin of the bright frame are independent of magnitude. If either quantity varies systematically with $G$, the global fit may not represent the frame over the narrower magnitude range of a particular stellar sample. Each radio-star sample is divided into four bins of width 2~mag spanning $5\leq G<13$. For both the independently selected samples and the 66 common stars, the binning and the fits to the unbinned measurements use the mean $G$ magnitudes from the corresponding release.

Within each bin, the three orientation and three spin components are fitted jointly and plotted at the median $G$. In the unbinned fits, we model each orientation or spin component $p_k$ as a linear function of a magnitude or color variable $z_i$ for source $i$,
\begin{equation}\label{eq:frame-trend}
  p_k(z_i) = p_{k,0} + b_{p,k} z_i, \qquad k=X,Y,Z.
\end{equation}
Here $p_{k,0}$ is the component at $z_i=0$ and $b_{p,k}$ is its slope with respect to $z_i$. For the radio stars, $z_i=G_i-9$. In each star's observation equations, both the orientation $\epsilon_k$ at J2016.0 and the spin $\omega_k$ are evaluated at the star's magnitude. Centering the fits at $G=9$, close to the sample medians, reduces the covariance between each intercept and its slope.

For each release and sample, a single weighted fit to the unbinned stellar measurements yields all six intercepts and six slopes. The ratio of each slope to its residual-scaled standard error gives a $t$ statistic with $n-12$ degrees of freedom for $n$ scalar radio measurements.

Figure~\ref{fig:bright-orientation-g} shows the three orientation components at J2016.0 TCB as a function of $G$. Neither $\epsilon_X$ nor $\epsilon_Y$ shows a significant trend with $G$ in either release under either sample selection. The fitted $\epsilon_Z$ decreases toward fainter stars in both releases. For the independently selected samples, the $p$ values are 0.0690 in DR3 and 0.1382 in DR4. For the 66 common stars, the decrease is marginally significant at the 5\% level only in DR4 ($p=0.0525$ in DR3 and $p=0.0461$ in DR4). In both releases and for both selections, $\epsilon_Z$ peaks in the brightest bin, $5\leq G<7$.

\begin{figure}
\centering
\includegraphics[width=\linewidth]{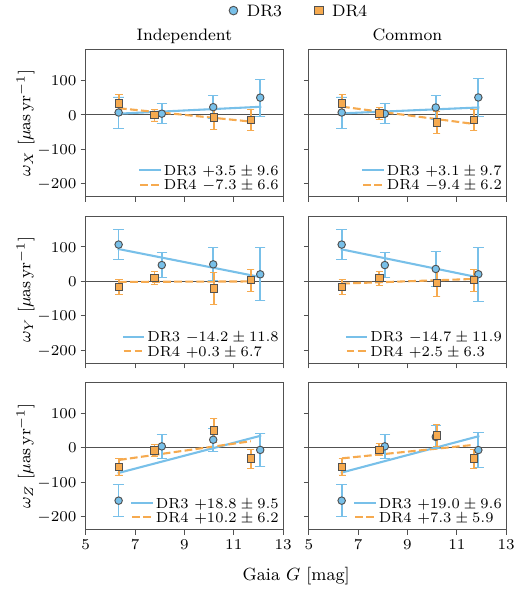}
\caption{Spin of the bright reference frame as a function of magnitude $G$. The rows show the $X$, $Y$, and $Z$ components from top to bottom. The left column uses the 68 stars retained in DR3 and the 71 in DR4. The right column uses the 66 stars in common. Stars are binned by their mean $G$ magnitudes in each release. The spin from each six-parameter rotation fit is plotted at the bin's median $G$. Blue circles mark DR3 and orange squares DR4. The solid DR3 and dashed DR4 lines are fits to individual stars using each release's $G$. Each panel lists both slopes in $\mu\mathrm{as}\,\mathrm{yr}^{-1}\,\mathrm{mag}^{-1}$. Error bars and slope uncertainties are residual-scaled $1\sigma$ standard errors.}\label{fig:bright-spin-g}
\end{figure}

The fitted $\omega_Z$ increases toward fainter stars in both releases, with shallower slopes in DR4 (Fig.~\ref{fig:bright-spin-g}). Of the 12 spin slopes, only those for $\omega_Z$ in the two DR3 samples reach the nominal 5\% significance level. For both selections, the slopes differ most between releases along $Y$. All three slopes have smaller residual-scaled uncertainties in DR4. The fitted spin vector varies less with $G$ in DR4 for both selections, with $\lVert\mathrm{d}\boldsymbol{\omega}/\mathrm{d}G\rVert$ falling from 24.3 to $12.2~\mu\mathrm{as}\,\mathrm{yr}^{-1}\,\mathrm{mag}^{-1}$ for the common stars. In both releases and for both selections, $\omega_Z$ is most negative in the brightest bin, while the binned DR3 estimates of $\omega_Y$ are largest in the brightest bin.

Gaia uses gates on its charge-coupled devices to shorten the effective exposure time for bright stars \citep{Crowley2016}. Each gate configuration requires a separate astrometric calibration \citep{Lindegren2020}. Residual errors in the astrometric calibration of these short exposures could contribute to the offsets in the $5\leq G<7$ bin in Figs.~\ref{fig:bright-orientation-g} and~\ref{fig:bright-spin-g}.

The radio-star measurements show that the bright Gaia DR4 frame has a smaller fitted orientation offset at J2016.0 and about one-third the fitted spin amplitude of DR3 relative to the radio frame. These results hold both when the stars are selected independently for each release and when the fits are restricted to the 66 stars in common. In the independently selected samples, $\epsilon_Z$ and $\omega_Y$ each differ from zero by more than two residual-scaled standard errors in DR3, whereas all six components lie within this threshold in DR4. Both releases show a weak tendency for $\epsilon_Z$ to decrease toward fainter magnitudes, but only the DR4 slope marginally reaches the nominal $5\%$ significance level for the common stars. The magnitude dependence of the fitted spin appears weaker in DR4 than in DR3.

\begin{table*}
\caption{Orientation of the faint reference frame relative to ICRF3 S/X measured with QSO-like sources.}
\label{tab:qso}
\centering
\small
\begin{tabular}{@{}lllllll@{}}
\hline\hline
Solution & Epoch & Candidates & Retained & $\varepsilon_X$ & $\varepsilon_Y$ & $\varepsilon_Z$ \\
 & (yr) & & & ($\mu\mathrm{as}$) & ($\mu\mathrm{as}$) & ($\mu\mathrm{as}$) \\
\hline
Gaia-CRF3, published & J2016.0 & 3142 & 2738 & $+3.41\pm6.71$ & $+8.99\pm6.50$ & $-1.47\pm6.04$ \\
Gaia-CRF4, full & J2017.5 & 3384 & 2917 & $+0.03\pm6.06$ & $-0.28\pm5.91$ & $+0.15\pm5.43$ \\
DR3, common candidates & J2016.0 & 3094 & 2720 & $+5.65\pm6.74$ & $+8.59\pm6.51$ & $-0.72\pm6.07$ \\
DR4, common candidates & J2017.5 & 3094 & 2686 & $-0.14\pm6.09$ & $-1.05\pm5.94$ & $-0.71\pm5.46$ \\
\hline
\end{tabular}
\tablefoot{The uncertainties are scaled standard errors. The first row reproduces Eq.~(13) of \citet{GaiaCRF3}. The second row uses all Gaia-CRF4 S/X common sources. The last two rows use the same candidates with independent rejection at each epoch.}
\end{table*}

\section{Examining the Gaia DR4 faint celestial reference frame relative to ICRF3 S/X}\label{sec:faint-frame}
\subsection{Global orientation}

For the ICRF3 S/X samples in Sect.~\ref{sec:qso-data}, the ICRF3 positions are propagated to each Gaia epoch using the tangential projection of the Galactic acceleration \citep{Charlot2020}, with amplitude 5.8~$\mu\mathrm{as}\,\mathrm{yr}^{-1}$ toward $(\alpha,\delta)=(266.4^\circ,-29.0^\circ)$. For source $i$, let $d_i=(\Delta\alpha_*,\Delta\delta)^{\mathsf{T}}$ denote the Gaia position minus the propagated radio position in the tangent plane. In the Gaia-CRF3 convention \citep{GaiaCRF3}, the modeled difference is $B_i\boldsymbol\varepsilon$, where $\boldsymbol\varepsilon=(\varepsilon_X,\varepsilon_Y,\varepsilon_Z)^{\mathsf{T}}$ is the orientation correction at the Gaia catalog epoch and $B_i=-P_i$ is the orientation design matrix from Eq.~\eqref{eq:projection} with the sign appropriate to these differences. The covariance $S_i$ of $d_i$ is the sum of the optical and radio position covariance matrices, and the weight matrix is $S_i^{-1}$.

We fit a rigid orientation to the positions in each release using the estimator and residual-based covariance scale of \citet[Appendices~E.3--E.4]{GaiaCRF3}.

Table~\ref{tab:qso} compares the published Gaia-CRF3 orientation with the full Gaia-CRF4 solution and the two fits starting from the same 3094 candidates. The full DR4 fit gives an orientation amplitude of $0.32~\mu\mathrm{as}$. With independent outlier rejection in each release, the fits starting from the 3094 common candidates give amplitudes of $10.31~\mu\mathrm{as}$ for DR3 at J2016.0 and $1.28~\mu\mathrm{as}$ for DR4 at J2017.5. The root mean square (rms) of the three scaled component uncertainties decreases by 9.5\% from DR3 to DR4. In both DR4 fits, each component lies within one scaled standard error of zero.

\begin{figure}[!bp]
\centering
\includegraphics[width=\linewidth]{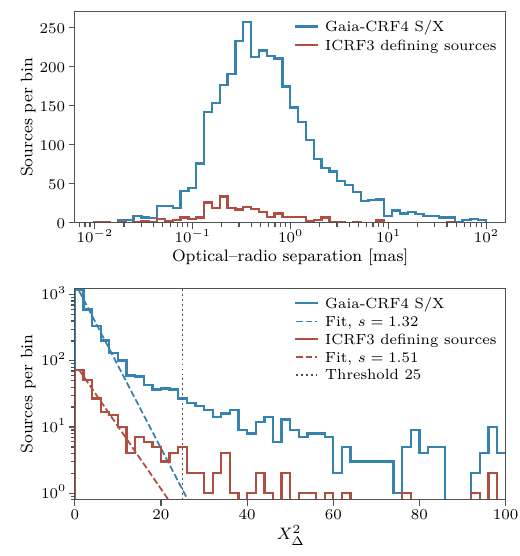}
\caption{Optical--radio separations at J2017.5 for the 3384 QSO-like sources common to Gaia DR4 and ICRF3 S/X. Blue histograms show the full sample and red histograms the subset of 268 ICRF3 defining sources. The upper panel gives source counts in logarithmic bins of angular separation. The lower panel uses bins of width 2 in squared normalized separation, $X_\Delta^2$, calculated with the combined optical and radio position covariance. Dashed curves in the same colors give the expected bin counts from exponential models fitted separately to the two samples over $X_\Delta^2<10$. The dotted line marks the significant-offset threshold of 25. For 251 sources, $X_\Delta^2$ exceeds the plotted limit of 100.}\label{fig:offset}
\end{figure}

\subsection{Optical--radio offsets of individual QSO-like sources}

The angular separation of source $i$ is $\Delta_i=\lVert d_i\rVert$ without the above orientation correction. Its squared normalized separation is $X_{\Delta,i}^2=d_i^{\mathsf{T}}S_i^{-1}d_i$. For the full DR4 sample of 3384 sources, the median optical--radio separation is 0.505~mas and the median semimajor axis of the Gaia position-error ellipse is 140~$\mu\mathrm{as}$. For the 3094 sources common to both releases, the median angular separation decreases from 0.513~mas in DR3 to 0.456~mas in DR4, while the median semimajor axis decreases from 195 to 128~$\mu\mathrm{as}$. To assess the scatter relative to the measurement uncertainties, each component of $d_i$ is normalized by the square root of the corresponding diagonal element of $S_i$. The robust scatter estimate (RSE) of each normalized component is defined as 0.390152 times the difference between its 90th and 10th percentiles and equals the standard deviation for a Gaussian distribution \citep[Sect.~4.2]{GaiaCRF3}. Despite the decrease in median angular separation from DR3 to DR4, the RSE increases from 1.86 to 2.20 in right ascension and from 1.76 to 1.95 in declination.

\begin{figure*}
\sidecaption
\includegraphics[width=120mm]{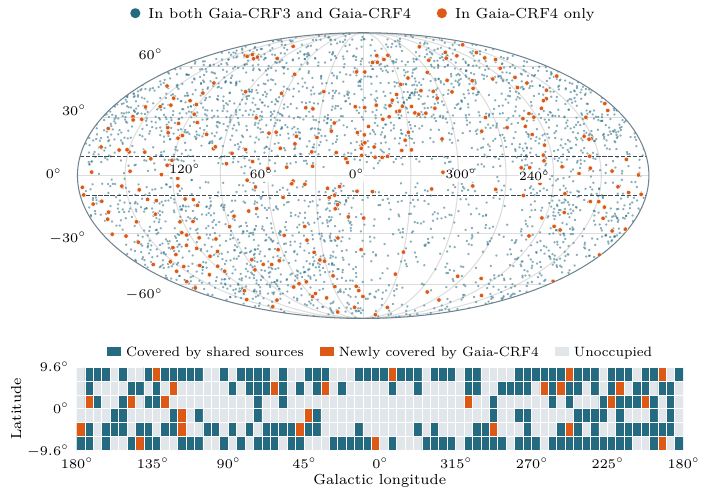}
\caption{Counterparts of Gaia-CRF4 and ICRF3 S/X in Galactic coordinates before orientation fitting. In the upper panel, teal points mark counterparts shared by Gaia-CRF3 and Gaia-CRF4, and orange points mark those found only in Gaia-CRF4. The dashed lines mark Galactic latitude $b=\pm10^\circ$. The grid has $72\times36$ equal-area cells spaced uniformly in Galactic longitude and $\sin b$. The lower panel shows the six rows with cell centers at $|b|<10^\circ$. Teal cells contain shared sources. Light gray cells are empty. Orange cells gain their first source in Gaia-CRF4, increasing coverage from 186 to 212 of 432 cells, or from 43.06\% to 49.07\%.}\label{fig:faint-sky}
\end{figure*}

The fraction of common sources with significant optical--radio offsets ($X_\Delta^2>25$) increases from 12.86\% in DR3 to 15.61\% in DR4 with the median angular separation decreasing from 2.20 to 1.85~mas. Comparing Gaia DR2 and EDR3 with ICRF3 S/X, \citet{Xu2021Structure} found that some optical--radio offsets exceeded their normalized separation threshold of $X_\rho>3$ only in EDR3. The smaller positional uncertainties in DR4 make it possible to detect smaller optical--radio offsets in individual sources, even though the global orientation of the faint frame is consistent with alignment to ICRF3 S/X. Before fitting, 546 of the 3384 DR4 sources have $X_\Delta^2>25$. Among the 268 ICRF3 defining sources, 43 exceed this threshold and the median separation is 0.273~mas. The residual-based selection in Appendix~\ref{app:qso-rejection} retains 79 of the 546 sources with significant pre-fit offsets. For a Gaia proper-motion vector $\boldsymbol\mu$ with covariance $C_\mu$, its squared significance is $X_\mu^2=\boldsymbol\mu^{\mathsf{T}} C_\mu^{-1}\boldsymbol\mu$ \citep[Eq.~(3)]{GaiaCRF3}. The median $X_\mu^2$ is 1.81 among the 3384 DR4 sources with a valid proper-motion covariance and 2.38 among the 546 such sources with significant position offsets.

As in \citet[Sect.~4.2]{GaiaCRF3}, an exponential distribution with rate $1/(2s^2)$ models the central part of the $X_\Delta^2$ distribution in Fig.~\ref{fig:offset}. The factor $s$ scales the combined optical and radio position standard errors. While the exponential curves in Gaia-CRF3 were fitted by eye, we estimate $s$ by maximum likelihood using the truncated exponential distribution. Our fit of the truncated distribution to the 2450 DR4 sources with $X_\Delta^2<10$ gives $\hat{\lambda}=0.288$, corresponding to $s=(2\hat{\lambda})^{-1/2}=1.32$. Extrapolating the fitted exponential model to the full range $X_\Delta^2\geq0$ gives an estimated $2450/[1-\exp(-10\hat{\lambda})]$ small-offset sources, corresponding to 76.7\% of the full DR4 sample. For the 268 defining sources, the same procedure gives $s=1.51$ and a fraction of 77.0\%. For $X_\Delta^2>25$, the model predicts only 1.93 and 0.89 sources from the small-offset populations of the full and defining samples, respectively, compared with the observed counts of 546 and 43. The excess of large normalized separations cannot therefore be explained by a uniform rescaling of the Gaussian position uncertainties alone.

\subsection{Additional Gaia-CRF4 counterparts}\label{sec:faint-additions}

The 290 S/X counterparts found only in Gaia-CRF4 are fainter and redder than the 3094 shared sources. Their median DR4 $G$ magnitudes are 20.64 and 18.94, respectively, and their median $G_{\rm BP}-G_{\rm RP}$ colors are 1.53 and 0.83~mag. Even within $20.5\leq G<21$, the 146 additional sources have a larger median separation than the 158 shared sources, 2.151 versus 1.259~mas. The median Gaia error semimajor axes are 1.429 and 0.641~mas, respectively.

As in \citet[Eq.~(29)]{Lindegren2020}, the trace of the orientation normal matrix $B_i^{\mathsf{T}} S_i^{-1}B_i$ measures each source's contribution to the orientation fit. The 230 additional counterparts retained in the full DR4 fit make up nearly 8\% of the sample but contribute only 0.592\% of the total trace. Separate DR4 fits to the shared and full samples show that including the additional counterparts reduces the rms scaled orientation uncertainty by only 0.54\%.

The additional sources improve sampling near the Galactic plane. The region at $|b|<10^\circ$ contains 18.28\% of the additional sources and 8.95\% of the shared sources. The additional counterparts occupy 87 previously empty sky cells, 26 of them at low Galactic latitude (Fig.~\ref{fig:faint-sky}).

The principal benefit of the additional Gaia-CRF4 counterparts is the extension of the optical--radio frame link to fainter magnitudes and previously unsampled regions of the sky, particularly near the Galactic plane. Their larger optical position uncertainties, evident even at comparable magnitudes, limit the gain in global orientation precision.

\begin{figure*}
\sidecaption
\includegraphics[width=120mm]{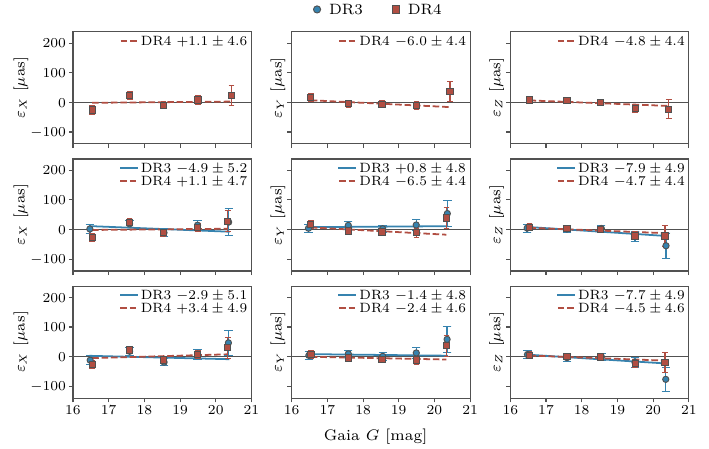}
\caption{Faint-frame orientation relative to ICRF3 S/X as a function of mean $G$ at J2016.0 for DR3 and J2017.5 for DR4. The top row uses the 2917 sources retained in the full DR4 fit. From the 3094 common candidates, the middle row uses the 2720 DR3 and 2686 DR4 sources retained independently, and the bottom row uses the 2663 retained in both. Blue circles and red squares show the DR3 and DR4 orientations fitted in bins and plotted at each bin's median $G$. The solid DR3 and dashed DR4 lines are fits to individual sources. Each panel lists the slopes in $\mu\mathrm{as}\,\mathrm{mag}^{-1}$. Error bars and slope uncertainties are residual-scaled $1\sigma$ standard errors.}\label{fig:faint-orientation-g}
\end{figure*}

\begin{figure*}
\sidecaption
\includegraphics[width=120mm]{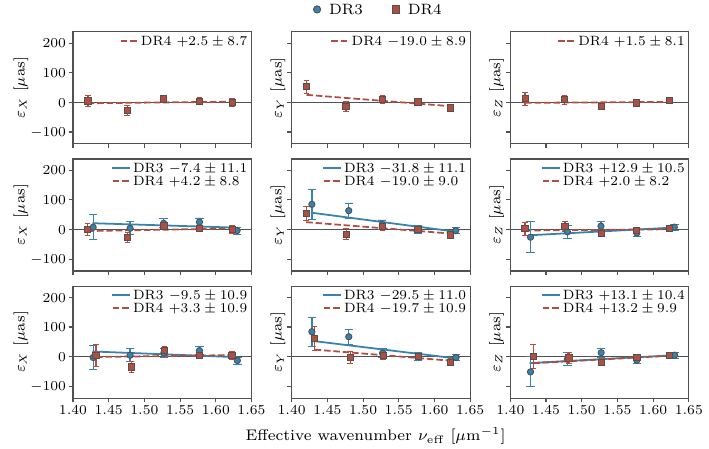}
\caption{Faint-frame orientation across the full range of astrometric effective wavenumber $\nu_{\rm eff}$. The top row uses the 2912 sources with measured $\nu_{\rm eff}$ retained in the full DR4 fit. The middle row uses 2008 DR3 and 2682 DR4 sources retained independently from the common candidates. The bottom row uses the same 1978 sources with measurements in both retained samples. Each release supplies its own wavenumbers. Points mark the median wavenumber of bins. Symbols, lines, and error bars follow Fig.~\ref{fig:faint-orientation-g}. Each slope gives the change in orientation in $\mu\mathrm{as}$ per $0.1~\mu\mathrm{m}^{-1}$ increase in $\nu_{\rm eff}$.}\label{fig:faint-orientation-color}
\end{figure*}

\subsection{Magnitude and color dependence of the orientation}\label{sec:faint-orientation-trends}

The separations in Fig.~\ref{fig:offset} give the size of each optical--radio offset. Fitting both components of the optical--radio position difference preserves information about the direction of each offset. Following \citet[Appendix~E.5]{GaiaCRF3}, we apply Eq.~\eqref{eq:frame-trend} to the orientation components $p_k=\varepsilon_k$. The magnitude fit uses $z_i=G_i-19$, with the mean $G$ magnitude taken from the release being fitted. In the separate color fit, $z_i=(\nu_{{\rm eff},i}-1.55)/0.1$, where $\nu_{\rm eff}$ is that release's astrometric effective wavenumber in $\mu\mathrm{m}^{-1}$ and increases toward bluer sources. Common reference values near the sample medians reduce the covariance between each intercept and its slope and allow a comparison of the two releases at the same magnitude or color.

The trend fits retain the weights $S_i^{-1}$ from the global orientation solution. The first sample comprises the sources retained in the full Gaia-CRF4 fit. For the 3094 common candidates, each trend is fitted separately to the sources retained independently in each release. To assess the effect of sample selection, we repeat the comparison with only the sources retained in both releases, requiring valid $G$ magnitudes in both catalogs for the magnitude analysis and valid $\nu_{\rm eff}$ values in both for the color analysis. Each trend fit jointly estimates the three orientation components $\varepsilon_{k,0}$ at $z_i=0$ and their slopes $b_{\varepsilon,k}$ with respect to $z_i$, for $k=X,Y,Z$. Each of the $N$ sources contributes two tangent-plane position differences, $\Delta\alpha_*$ and $\Delta\delta$, leaving $2N-6$ residual degrees of freedom. The covariance matrix of the three intercepts and three slopes is scaled by $Q/(2N-6)$, where $Q$ is the weighted residual sum of squares. A separate $t$ test is applied to each slope at the nominal 5\% level.

None of the three orientation components shows a significant linear trend with $G$ in any of the samples in Fig.~\ref{fig:faint-orientation-g}. Over the full color range in Fig.~\ref{fig:faint-orientation-color}, only $\varepsilon_Y$ shows a significant trend in the independently retained samples. The full and common-candidate DR4 fits both give about $-19\pm9~\mu\mathrm{as}$ per $0.1~\mu\mathrm{m}^{-1}$ increase in $\nu_{\rm eff}$. For the 1978 sources retained in both releases, the DR4 slope changes little but becomes less precise, at $-19.7\pm10.9~\mu\mathrm{as}$ ($p=0.071$). The DR3 slope remains significant at $-29.5\pm11.0~\mu\mathrm{as}$ ($p=0.007$).

Excluding sources with $\nu_{\rm eff}<1.45~\mu\mathrm{m}^{-1}$ leaves no significant $Y$ slope in any DR4 selection. For the 1937 independently retained DR3 sources, the slope remains significant at $-29.4\pm12.6~\mu\mathrm{as}$ per $0.1~\mu\mathrm{m}^{-1}$ ($p=0.020$). For the 1876 common sources meeting the cut in both catalogs, neither slope is significant. Detection of the color trend is sensitive to both the red end of the sample and the retention criteria.

Gaia DR4 retains the stability of the faint-frame orientation with magnitude found in DR3 and exhibits a weaker apparent dependence on color. The weaker color dependence persists when the comparison is restricted to the same sources, and the additional Gaia-CRF4 counterparts have little effect on the DR4 color slope. This apparent improvement may therefore primarily reflect differences between the astrometric solutions of the two releases.

\subsection{Magnitude and color dependence of the global spin}\label{sec:faint-spin}

The S/X positions constrain the orientation at each catalog epoch. The apparent proper motions of a larger sample of distant QSO-like sources constrain the spin. Of the $1\,607\,640$ sources common to Gaia-CRF3 and Gaia-CRF4, three lack complete DR4 astrometry. Both global spin fits start from the remaining $1\,607\,637$ sources.

\begin{figure}
\centering
\includegraphics[width=\linewidth]{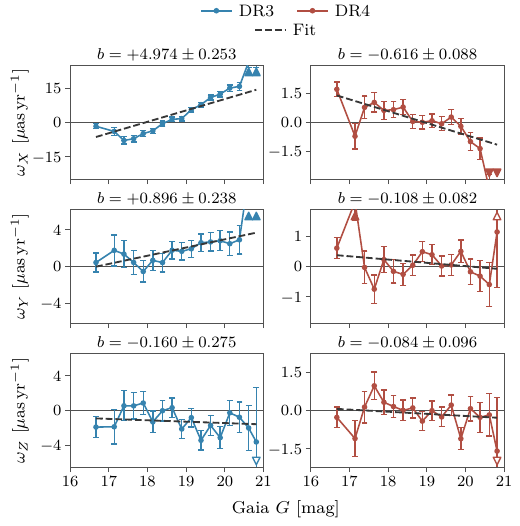}
\caption{Spin versus mean $G$ for $1\,600\,663$ DR3 sources at left and $1\,597\,742$ DR4 sources at right, all with $G<21$. Solid lines connect the bin estimates at their median $G$. Dashed lines show the fits to individual proper motions. Each panel has a separate linear scale centered on zero. Filled triangles mark off-scale estimates. Open triangles mark error bars that cross a limit while the estimate remains in view. All uncertainties are scaled $1\sigma$ standard errors. The slopes $b$ are in $\mu\mathrm{as}\,\mathrm{yr}^{-1}\,\mathrm{mag}^{-1}$.}\label{fig:faint-spin-g}
\end{figure}

The apparent proper motion due to the acceleration of the Solar System barycenter is subtracted from the observed proper motion after projection onto the tangent plane at each source. For DR3 and DR4, we adopt the EDR3 measurement of \citet[Table~2]{GaiaAccelerationEDR3} and the result of \citet[Table~2]{GaiaAccelerationDR4}, respectively. The tangential components of $\boldsymbol{\omega}\times\hat{\boldsymbol r}_i$ are fitted to the corrected proper motions using the full proper-motion covariance matrix of each source. The design matrix is $B_i=-P_i$, with $P_i$ given by Eq.~\eqref{eq:projection}. For the global spin fit in each release, the selection procedure in Appendix~\ref{app:qso-rejection} is applied to the normalized proper-motion residuals. This selection and the scaling of the formal parameter covariances in the global, trend, and bin fits follow \citet[Appendix~E.3 and Eq.~(E.24)]{GaiaCRF3}. The adopted acceleration is treated as fixed when estimating uncertainties.

Table~\ref{tab:faint-spin} gives the global fits with scaled $1\sigma$ errors. The two releases retain $1\,595\,580$ sources in common. All three DR3 components differ individually from zero beyond three scaled standard errors. The largest is $\omega_X$. The fitted amplitude falls from $3.849~\mu\mathrm{as}\,\mathrm{yr}^{-1}$ in DR3 to $0.272~\mu\mathrm{as}\,\mathrm{yr}^{-1}$ in DR4. Each DR4 component lies within two scaled standard errors of zero, with uncertainties about one third of those in DR3.

\begin{table}[bp]
\centering
\caption{Global spin of the sources common to Gaia-CRF3 and Gaia-CRF4.}
\label{tab:faint-spin}
\small
\begin{tabular}{@{}lll@{}}
\hline\hline
Quantity & DR3 & DR4 \\
\hline
Candidates       & $1\,607\,637$    & $1\,607\,637$    \\
Retained sources & $1\,602\,436$    & $1\,600\,423$    \\
$\omega_X$ ($\mu\mathrm{as}\,\mathrm{yr}^{-1}$) & $+3.242\pm0.301$ & $+0.188\pm0.106$ \\
$\omega_Y$ ($\mu\mathrm{as}\,\mathrm{yr}^{-1}$) & $+1.706\pm0.279$ & $+0.164\pm0.098$ \\
$\omega_Z$ ($\mu\mathrm{as}\,\mathrm{yr}^{-1}$) & $-1.181\pm0.321$ & $-0.108\pm0.113$ \\
\hline
\end{tabular}
\end{table}

\begin{figure}
\centering
\includegraphics[width=\linewidth]{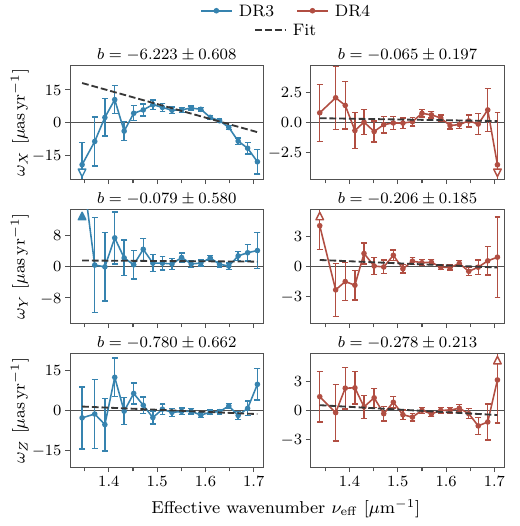}
\caption{Spin versus astrometric effective wavenumber for DR3 at left and DR4 at right over $1.24<\nu_{\rm eff}<1.72~\mu\mathrm{m}^{-1}$. Each bin is plotted at the median wavenumber of its retained sources. Symbols, lines, and uncertainties follow Fig.~\ref{fig:faint-spin-g}. Each slope $b$ gives the change in spin in $\mu\mathrm{as}\,\mathrm{yr}^{-1}$ per $0.1~\mu\mathrm{m}^{-1}$ increase in $\nu_{\rm eff}$.}\label{fig:faint-spin-color}
\end{figure}

For the spin components $p_k=\omega_k$, Eq.~\eqref{eq:frame-trend} is fitted separately for magnitude and color, with $z_i$ as defined in Sect.~\ref{sec:faint-orientation-trends}. The trend and bin fits require a measured $G$ in both releases, excluding 20 sources without a DR3 magnitude. The global selection is repeated independently in each release for the remaining $1\,607\,617$ candidates. The resulting sample in each release is held fixed when applying the magnitude or color limits. For $N$ fitted sources, each slope is compared with zero using a $t$ test with $2N-6$ degrees of freedom at the nominal 5\% level.

We restrict the magnitude fits to sources with $G<21$ because proper-motion errors increase toward the EDR3 faint limit \citep[Table~3]{GaiaEDR3Summary} and stellar contamination increases at $G>21$ in the extragalactic sample selected by the DR4 Discrete Source Classifier \citep{Jamal2026}. The $\omega_X$ slope reverses sign from $+4.974\pm0.253$ in DR3 to $-0.616\pm0.088~\mu\mathrm{as}\,\mathrm{yr}^{-1}\,\mathrm{mag}^{-1}$ in DR4 (Fig.~\ref{fig:faint-spin-g}). The positive DR3 slope agrees qualitatively with the trend reported by \citet{Liao2021EDR3} for EDR3 quasars with five-parameter solutions. In DR3, the slope of $\omega_Y$ is also significantly positive, with $p=1.66\times10^{-4}$. Neither $\omega_Y$ in DR4 nor $\omega_Z$ in either release shows a significant linear trend with $G$.

The separate color fits are restricted to the EDR3 image-profile calibration interval for $\nu_{\rm eff}$, $1.24<\nu_{\rm eff}<1.72~\mu\mathrm{m}^{-1}$ \citep{Lindegren2021}. More DR4 sources have measured wavenumbers, giving $1\,599\,148$ sources in this interval for DR4 and $1\,206\,742$ for DR3. In DR3, $\omega_X$ decreases toward bluer sources by $6.223\pm0.608~\mu\mathrm{as}\,\mathrm{yr}^{-1}$ per $0.1~\mu\mathrm{m}^{-1}$ increase in $\nu_{\rm eff}$ (Fig.~\ref{fig:faint-spin-color}), consistent with the color dependence reported by \citet{Liao2021EDR3} for EDR3. The other two DR3 components and all three DR4 components show no significant color trend. Neither proper-motion sample shows the $Y$-axis color trend seen in the ICRF3 S/X counterpart positions in Fig.~\ref{fig:faint-orientation-color}.

The common sample includes both five- and six-parameter astrometric solutions in DR3 \citep{GaiaCRF3}. \citet{Liao2021EDR3} reported larger systematic proper-motion biases for EDR3 QSOs with six-parameter solutions. To test the sensitivity of the spin estimates to these sources, we repeated the analysis for both releases using only common sources with five-parameter solutions in DR3. As in the full sample, the fitted spin amplitude is smaller and the magnitude dependence weaker in DR4 than in DR3. Only DR3 shows a significant color dependence.

\subsection{Spatial structure of the position differences}

The expansion in vector spherical harmonics (VSH) described by \citet{GaiaCRF3} separates spatial patterns in the optical--radio position offsets by angular scale. The fits use the Gaia minus ICRF3 S/X position differences for all 3142 DR3 counterparts and all 3384 DR4 counterparts, before outlier rejection or subtraction of the fitted frame rotation. Separate fits for each release cover maximum degrees $\ell_{\max}=1,2,\ldots,10$. For each $\ell_{\max}$, a generalized least-squares fit jointly estimates all toroidal and spheroidal coefficients through that degree. Table~\ref{tab:vsh-dipole} gives the three rotation and three glide components derived from the degree-one terms of each fit. At every $\ell_{\max}$, all six components have smaller formal standard errors in DR4 than in DR3. For the power tests, the formal coefficient covariance matrix of each fit is scaled by its reduced $\chi^2$. We use the $\ell_{\max}=10$ fits for the comparison of the DR3 and DR4 displacement fields because they retain the full range of angular scales examined in both releases. Each of these fits has 240 real coefficients, and the reduced $\chi^2$ is 49.67 for DR3 and 58.33 for DR4. At each degree, we test the toroidal and spheroidal powers separately using the scaled coefficient variances in Eq.~(87) of \citet{Mignard2012}. Across all ten choices of $\ell_{\max}$, no individual power is significant at the nominal 5\% level in either release.

For each fit, the all-sky 90th percentile is calculated from the displacement amplitudes at the centers of 2592 equal-area sky cells. At $\ell_{\max}=10$, 24.8\% of cells at $|b|<10^\circ$ exceed this threshold in DR3 and 25.2\% in DR4, compared with 7.1\% and 7.0\%, respectively, at higher latitudes. In both releases, the fraction is higher near the Galactic plane for every fit except $\ell_{\max}=3$. This exception may reflect the sensitivity of the low-degree VSH analysis to individual sources with large optical--radio position offsets.

To compare the spatial structure beyond the global rotation and glide, the degree-one terms are excluded from the $\ell_{\max}=10$ solutions for both releases. The displacement fields are then reconstructed by summing all VSH terms with $2\leq\ell\leq10$ on the same sky grid. The rms of the displacement vector lengths over all grid cells is 393.6~$\mu\mathrm{as}$ for DR3 and 335.5~$\mu\mathrm{as}$ for DR4. Subtracting the DR3 vector from the DR4 vector at each cell center gives a difference field with an rms amplitude of 180.2~$\mu\mathrm{as}$. The normalized inner product of the two fields is 0.890, indicating similar spatial patterns despite the smaller rms amplitude in DR4. The full-sample fits use different source sets and share the radio positions of the common sources.

At its reference epoch, the Gaia DR4 faint frame is consistent with alignment to ICRF3 S/X. For the same set of candidate sources, the fitted orientation offset is smaller and the orientation is more precisely determined in DR4 than in DR3. Neither release shows a significant magnitude dependence of the orientation. With the full color range, only the DR3 $Y$ trend remains significant for the sources retained in common. Excluding the reddest sources removes this detection in the matched sample. No significant toroidal or spheroidal power is detected at any of the degrees examined in either release. The 3094 common sources have a smaller median optical--radio separation in DR4, although a larger fraction show offsets that are significant. In the larger sample common to Gaia-CRF3 and Gaia-CRF4, each global spin component differs significantly from zero in DR3 but is consistent with zero in DR4. Toward fainter sources, $\omega_X$ increases in DR3 and decreases much more gradually in DR4. Only $\omega_X$ in DR3 shows a significant color trend, decreasing toward bluer sources.

\section{Conclusions}\label{sec:conclusions}

The bright Gaia DR4 frame is more closely aligned with the radio frame and has about one-third the fitted spin amplitude of DR3. Both improvements persist for the 66 common stars. For the independently selected samples, the DR4 orientation offset remains smaller when both orientations are propagated to J2017.5. Of the orientation components at J2016.0, $\epsilon_Z$ decreases toward fainter stars in both releases, but only the DR4 fit to the common stars reaches the nominal 5\% level. The only spin slopes to reach this level are the weak positive slopes of $\omega_Z$ in the two overlapping DR3 samples.

At faint magnitudes, the Gaia DR4 frame is aligned with ICRF3 S/X at J2017.5 within the measurement uncertainties. For the same set of ICRF3 S/X candidates, the orientation is more precisely determined in DR4 than in DR3. The additional 290 Gaia-CRF4 counterparts improve coverage near the Galactic plane but contribute little to the precision of the global orientation. Neither release shows a significant magnitude dependence of the faint-frame orientation. The apparent color dependence remains weaker in DR4 than in DR3 when the comparison is restricted to the same sources. Its statistical significance depends on the selection criteria and on whether the reddest sources are included.

In the full proper-motion sample of QSO-like sources, the fitted global spin amplitude is smaller in DR4 than in DR3. All three DR4 components are consistent with zero and are more precisely determined than in DR3. The magnitude dependence of spin is weaker in DR4, and the color dependence seen in DR3 is no longer detected.

Only two of the 86 radio stars lie south of $\delta=-30^\circ$ (Fig.~\ref{fig:radio-sky} in Appendix~\ref{app:radio-sky}). The extent to which this uneven sky distribution affects the estimated orientation and spin remains to be assessed. Future VLBI observations should include more radio stars in the southern hemisphere to improve the sky coverage and better constrain the rotation parameters of the bright Gaia reference frame. Reobserving stars with archival VLBI positions would extend the time baseline and improve sensitivity to the positional drift caused by frame spin \citep{Lindegren2020,Zhang2025}. The current fits neglect correlations between radio solutions that share observations or phase calibrators. A joint reduction of the archival and new data could propagate these correlations into the spin uncertainties. For binaries, observations at several orbital phases would help separate the relative motion of the optical photocenter and the radio-emitting component from frame spin. At faint magnitudes, the improved radio positions expected from ICRF4 \citep{Charlot2025,Gordon2025} could improve the alignment of the Gaia and radio celestial reference frames and reduce the radio contribution to the uncertainties in optical--radio position offsets.

\section*{Data availability}

Upon acceptance, we will deposit the complete radio astrometry of the 86 stars at the CDS as \texttt{tablec1.dat}. Appendix~\ref{app:catalog} gives an excerpt of Table~\ref{tab:stars}.

The Gaia DR3 and DR4 catalogs are available through the \href{https://gea.esac.esa.int/archive/}{ESA Gaia Archive}. The astrometry was taken from the \texttt{gaiadr3.gaia\_source} and \texttt{gaiadr4.gaia\_source} tables, respectively. The \href{https://datacenter.iers.org/products/reference-systems/celestial/icrf3/}{IERS Data Center} provides the ICRF3 S/X and K catalogs. Versions 2018b, 2024d, and 2025b of the Radio Fundamental Catalogue are available from \href{https://astrogeo.org/sol/rfc/}{Astrogeo}. The \href{https://naif.jpl.nasa.gov/pub/naif/generic_kernels/spk/planets/}{Jet Propulsion Laboratory} provides the DE440 ephemeris.

\begin{acknowledgements}
This work was supported by the National Key R$\&$D Program of China (Grant No. 2025YFA1614104), the National Natural Science Foundation of China (Grant No. 12673081), the Strategic Priority Research Program of the Chinese Academy of Sciences (Grant No. XDA0350205), the Talent Program of the Shanghai Branch of the Chinese Academy of Sciences (Grant No. CASSHB-QNPD-2023-016), and the International Partnership Program of the Chinese Academy of Sciences (Grant No. 018GJHZ2025032FN). This work has made use of data from the European Space Agency (ESA) mission \textit{Gaia} (\url{https://www.cosmos.esa.int/gaia}), processed by the \textit{Gaia} Data Processing and Analysis Consortium (DPAC, \url{https://www.cosmos.esa.int/web/gaia/dpac/consortium}). Funding for the DPAC has been provided by national institutions, in particular the institutions participating in the \textit{Gaia} Multilateral Agreement. This research has made use of the VizieR catalogue access tool and the cross-match service provided by CDS, Strasbourg.
\end{acknowledgements}

\bibliographystyle{aa}
\bibliography{references}

\begin{appendix}
\nolinenumbers
\section{Theoretical model for the rotation of the bright celestial reference frame}\label{app:bright-model}

The separate fits to Gaia DR3 and DR4 use the six-parameter rotation model of \citet{Lindegren2020}. For star $i$, the Gaia position, parallax, and proper motion at the catalog reference epoch $t_i$ serve as the reference astrometry. Each position offset is the measured radio position minus the position predicted from Gaia astrometry at the same radio epoch. Each proper-motion difference is the adopted radio proper motion minus the corresponding Gaia proper motion. To compare the two releases, we adopt the DR3 catalog epoch, $T_0=\mathrm{J2016.0}$ TCB, as the common reference epoch for both frame orientations. For each Gaia release $g\in\{\mathrm{DR3},\mathrm{DR4}\}$, $\boldsymbol\epsilon_{0,g}$ denotes the relative orientation of the radio and Gaia reference frames at $T_0$, and $\boldsymbol\omega_g$ denotes their constant relative spin. The orientation at epoch $t$ is then $\boldsymbol\epsilon_g(t)=\boldsymbol\epsilon_{0,g}+(t-T_0)\boldsymbol\omega_g$ \citep[Eq.~(5)]{Lindegren2020}. In the DR4 analysis, the stellar astrometry enters at its catalog epoch of J2017.5, while the fitted orientation refers to J2016.0 through the relation $\boldsymbol\epsilon_{0,\mathrm{DR4}}=\boldsymbol\epsilon_{\mathrm{DR4}}(\mathrm{J2017.5})-(1.5\,\mathrm{yr})\boldsymbol\omega_{\mathrm{DR4}}$.

Within each release, we omit the index $g$ and write the frame parameters as the column vector $x=(\boldsymbol\epsilon_0^{\mathsf{T}},\boldsymbol\omega^{\mathsf{T}})^{\mathsf{T}}$, where $\mathsf T$ denotes transposition. Both orientation and spin are resolved along the $X$, $Y$, and $Z$ axes of the International Celestial Reference System. Let $C_x$ be the covariance of $x$ at the starting epoch and $\Delta t$ be the new epoch minus the starting epoch. The constant-spin relation gives the covariance at the new epoch as $H C_x H^{\mathsf{T}}$, with propagation matrix
\begin{equation}
 H=\begin{pmatrix}I_3&\Delta t\,I_3\\0&I_3\end{pmatrix}.
\end{equation}
Here $I_3$ is the three-dimensional identity matrix and $0$ denotes a $3\times3$ zero matrix. Propagation from J2017.5 to J2016.0 corresponds to $\Delta t=-1.5\,\mathrm{yr}$. The orientation uncertainty at the new epoch therefore includes its covariance with spin.

At the catalog right ascension $\alpha_i$ and declination $\delta_i$ of star $i$, the eastward and northward position offsets are $\Delta\alpha_*=\Delta\alpha\cos\delta_i$ and $\Delta\delta$, where $\Delta\alpha$ and $\Delta\delta$ are the coordinate differences. The $2\times3$ matrix $P_i$ projects a small frame rotation onto these directions, which is
\begin{equation}
 P_i=\begin{pmatrix}
 \cos\alpha_i\sin\delta_i & \sin\alpha_i\sin\delta_i & -\cos\delta_i\\
 -\sin\alpha_i & \cos\alpha_i & 0
 \end{pmatrix}.
 \label{eq:projection}
\end{equation}
For star $i$, the $5\times6$ design matrix $K_i$ maps the three orientation components at $T_0$ and the three spin components in $x$ to first-order corrections to its Gaia astrometry at $t_i$. Its rows give, in order, the eastward and northward position corrections, the parallax correction, and the eastward and northward proper-motion corrections. Using the matrix of \citet[Eq.~(14)]{Lindegren2020} with the orientation evaluated at $t_i$ gives
\begin{equation}
 K_i x = \bigl[\,(P_i\boldsymbol\epsilon(t_i))^{\mathsf{T}},\;0,\;
                  (P_i\boldsymbol\omega)^{\mathsf{T}}\,\bigr]^{\mathsf{T}} .
 \label{eq:frame-contribution}
\end{equation}
The first two rows of $K_i$ therefore contain the blocks $P_i$ for orientation and $(t_i-T_0)P_i$ for spin. The latter block vanishes for DR3 and equals $(1.5\,\mathrm{yr})P_i$ for DR4. A rigid rotation leaves the parallax unchanged to first order. But the stellar parallax still enters the prediction of the radio positions and their covariance.

For the $n_i$ scalar radio measurements of star $i$, the vector $b_i$ contains the measured values minus those predicted from its Gaia astrometry. The $n_i\times5$ matrix $M_i$ maps small corrections with respect to the five stellar parameters at the Gaia reference values into first-order changes in the predicted radio measurements. The derivatives in \(M_i\) are evaluated by central differences about the Gaia astrometry. Let $C_i$ be the covariance of the five Gaia parameters and $V_i$ the covariance of the radio measurements. For a star observed at multiple epochs, the differences between measured and predicted values in $b_i$ and the corresponding derivatives in $M_i$ are stacked in the same order. Separate radio blocks have zero cross-covariance in $V_i$, while $M_i C_i M_i^{\mathsf{T}}$ retains the cross-epoch covariance arising from the shared Gaia astrometry. The design matrix $A_i$ maps $x$ into the radio observables, and $D_i$ is the covariance of $b_i$. With $N$ denoting the global normal matrix and $\hat{x}$ the generalized least-squares estimate of $x$, the reduced equations of \citet[Eqs.~(22)--(25)]{Lindegren2020} give
\begin{equation}
 \begin{aligned}
 A_i &= M_iK_i, & D_i &= V_i+M_i C_i M_i^{\mathsf{T}}, \\
 \hat{x} &= N^{-1}\sum_i A_i^{\mathsf{T}} D_i^{-1}b_i, &
 N &= \sum_i A_i^{\mathsf{T}} D_i^{-1}A_i .
 \end{aligned}
 \label{eq:gls}
\end{equation}
The formal covariance of $\hat{x}$ is $N^{-1}$. The fit for frame orientation and spin yields the residual vector $r_i=b_i-A_i\hat{x}$ for each star. The discrepancy $Q_i=r_i^{\mathsf{T}} D_i^{-1}r_i$ measures how closely the radio measurements agree with the predictions from the five-parameter Gaia astrometry, accounting for the uncertainties and correlations in both data sets \citep[Eq.~(27)]{Lindegren2020}.

\section{Treatment of outliers}\label{app:rejection}
\subsection{Radio-star rejection and solution stability}\label{app:radio-rejection}

\begin{figure*}
\centering
\includegraphics[width=.76\linewidth]{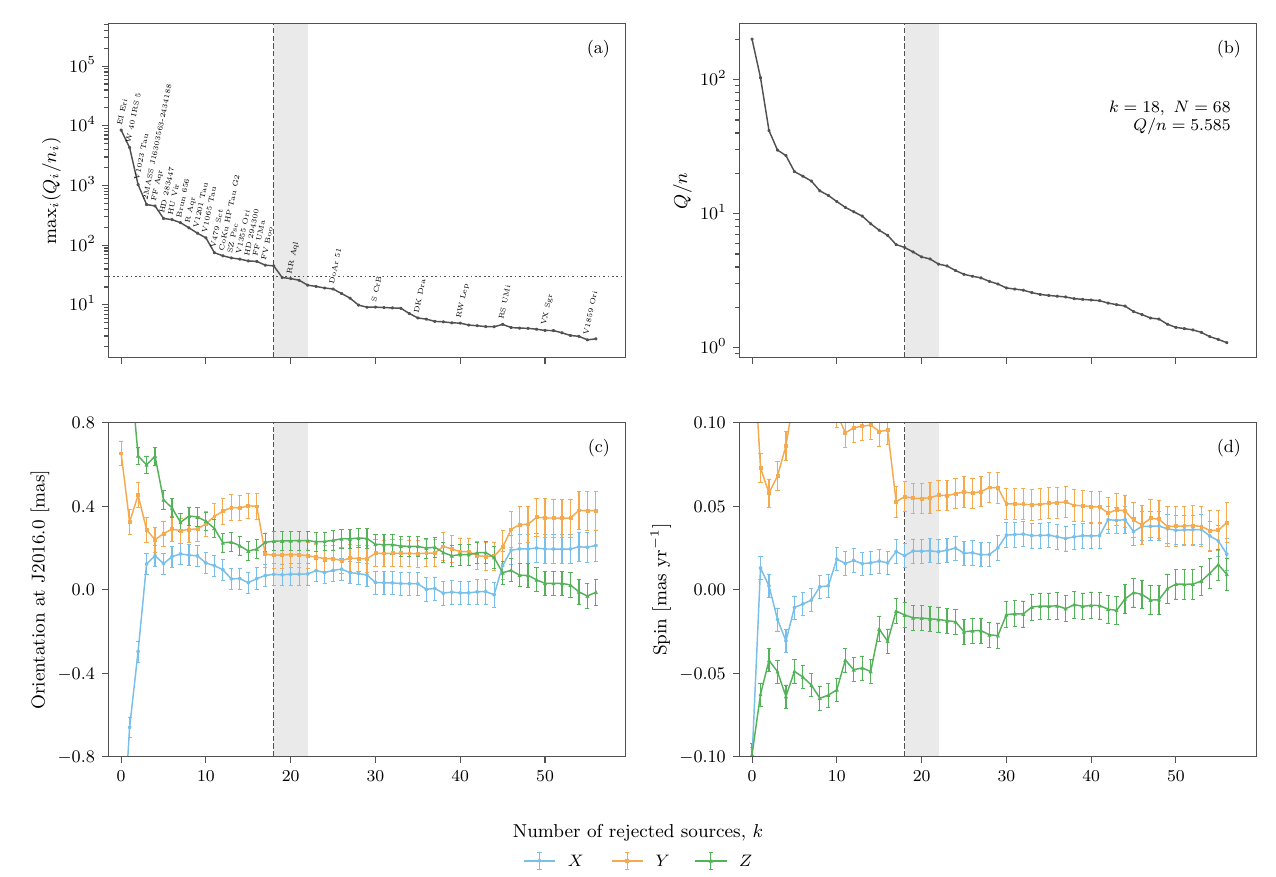}
\caption{Sensitivity of the estimated orientation and spin of the bright Gaia DR3 reference frame to the rejection of discrepant radio stars. At iteration $k$, the fit uses the stars remaining after $k$ rejections from the initial sample of 86. Panel (a) shows the largest discrepancy per radio measurement for an individual star, $\max_i(Q_i/n_i)$, and panel (b) shows the corresponding measure for the full retained sample, $Q/n$. Panels (c) and (d) give orientation at J2016.0 and spin, respectively, with formal $1\sigma$ uncertainties. Blue circles mark $X$, orange squares $Y$, and green triangles $Z$. The vertical dashed line marks the adopted 68-star solution at $k=18$. The gray band spans the stability test from $k=18$ to 22. The dotted line in panel (a) marks the upper bound of 30 applied at the last iteration of that interval. Some early estimates lie outside the displayed ranges.}\label{fig:dr3-iter}
\end{figure*}

\begin{figure*}
\centering
\includegraphics[width=.76\linewidth]{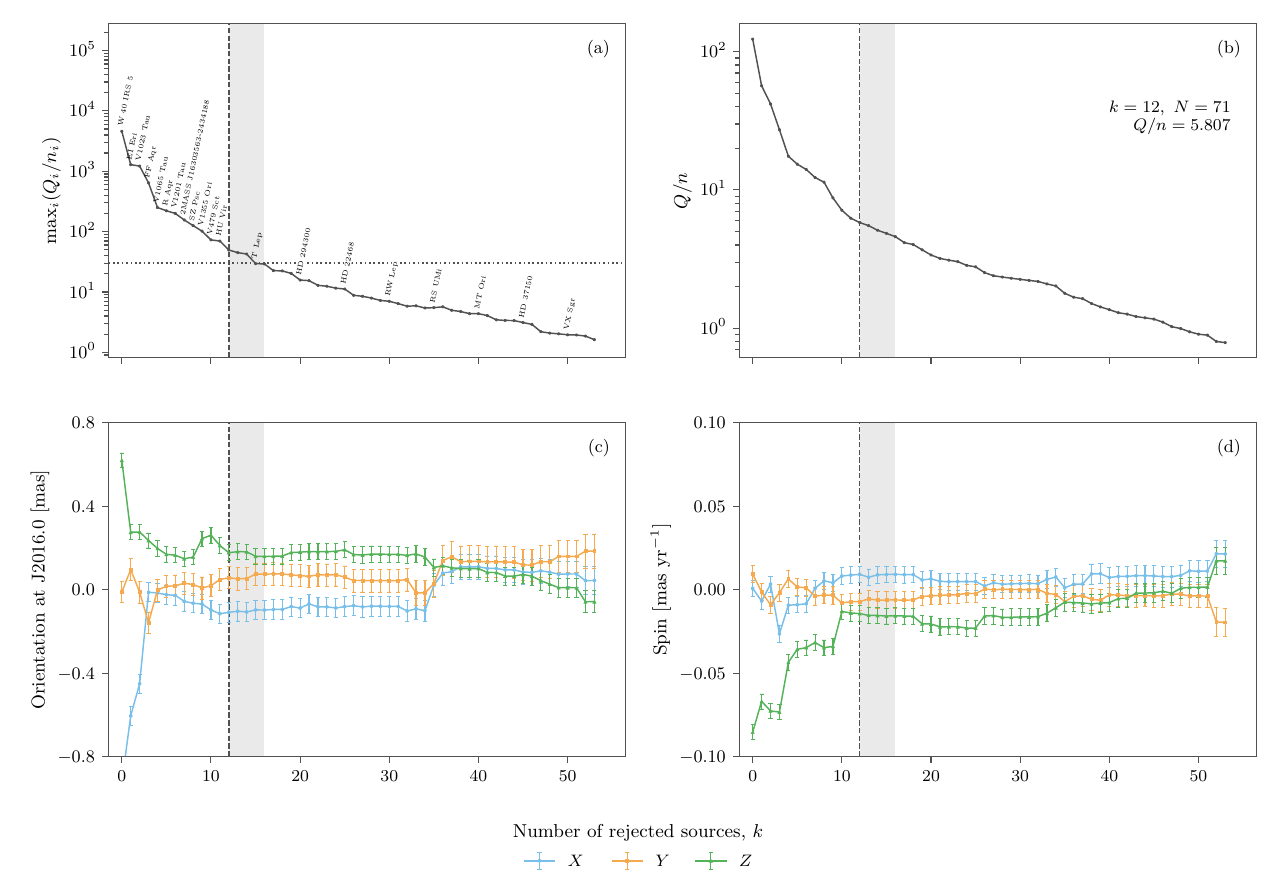}
\caption{Sensitivity of the estimated orientation and spin of the bright Gaia DR4 reference frame to the rejection of discrepant radio stars. After $k$ rejections, panels (a) and (b) give the largest individual $Q_i/n_i$ and the overall $Q/n$. Panels (c) and (d) give the orientation at J2016.0 and the spin with formal $1\sigma$ uncertainties. Blue circles mark $X$, orange squares $Y$, and green triangles $Z$. The vertical dashed line marks the adopted 71-star solution at $k=12$. The gray band spans the stability test from $k=12$ to 16. The dotted line in panel (a) marks the upper bound of 30 applied at the last iteration of that interval. Some early estimates lie outside the displayed ranges.}\label{fig:dr4-iter}
\end{figure*}

Successive fits track the discrepancies of the remaining stars and the evolution of the six frame parameters as stars are removed. \citet{Lindegren2020} adopted a baseline at $k=15$ for his 41-star DR2 sample. \citet{Zhang2025} adopted $k=17$ for their full bright sample after inspecting the stability of the solutions over neighboring iterations. For a consistent comparison, we apply the same stability criteria to both releases, with numerical thresholds chosen for the present stellar samples.

Let $S_k$ be the set of stars remaining after $k$ removals and $\hat{x}_k$ the frame parameters estimated from this set using Eq.~\eqref{eq:gls}. For each remaining star, the residual, discrepancy, and discrepancy per measurement are $r_{ik}=b_i-A_i\hat{x}_k$, $Q_{ik}=r_{ik}^{\mathsf{T}} D_i^{-1}r_{ik}$, and $d_{ik}=Q_{ik}/n_i$, where $n_i$ is the number of radio coordinates, motions, and parallaxes supplied by star $i$. All measurements of the star with the largest $d_{ik}$ are removed before the fit is repeated. Division by $n_i$ puts stars contributing different numbers of observables on a common discrepancy scale.

For each starting iteration $k$, the stability test covers the five solutions from $k$ through $k+4$. The adopted solution corresponds to the earliest $k$ for which all four of the following conditions are met.

\begin{itemize}
    \item At each iteration from $k+1$ through $k+4$, each of the six frame parameters differs from its value at $k$ by at most half its formal standard error at $k$.

    \item At each iteration from $k+1$ through $k+4$, the formal standard error of each parameter is at most 1.2 times its value at $k$.

    \item At iteration $k+4$, the largest discrepancy per measurement among the remaining stars satisfies $\max_{i \in S_{k+4}} d_{i,k+4} \leq 30$.

    \item At each iteration from $k$ through $k+4$, at least six stars with absolute position measurements remain to constrain the frame orientation.
\end{itemize}
Choosing the earliest qualifying $k$ retains the largest sample that satisfies these criteria. The earliest windows satisfying all four criteria begin after 18 stars have been removed for DR3 and 12 for DR4. In both releases, $Q/n$ continues to decrease over the shaded intervals in Figs.~\ref{fig:dr3-iter} and~\ref{fig:dr4-iter}, while the fitted orientation and spin remain stable.

\object{FV~Boo} remains in the adopted DR4 solution with $d_{i,12}=49.60$ because the upper limit of 30 applies at the end of the window, at $k=16$.

Following the discrepancy accounting of \citet{Lindegren2020}, let $Q=\sum_i Q_i$ and $n=\sum_i n_i$. The ratio $Q/n$ measures the discrepancy per radio observable. For each fit in Table~\ref{tab:bright}, the scale factor is $s_\nu=\sqrt{Q/(n-6)}$. The reported uncertainties are the formal standard errors multiplied by $s_\nu$. The fixed-star refits use the retained intersection with no further deletions.

\subsection{Selection of QSO-like sources by normalized residuals}\label{app:qso-rejection}

For QSO-like sources, the position difference is the Gaia position minus the propagated ICRF3 S/X position, reversing the order used in Appendix~\ref{app:bright-model}. At Gaia coordinates $(\alpha_i,\delta_i)$, the design matrix $B_i$ therefore has the opposite sign to $P_i$ in Eq.~\eqref{eq:projection}. At each step, the iterative procedure of \citet{GaiaCRF3} estimates the orientation vector $\hat{\boldsymbol\varepsilon}$ from the currently selected sources. For every initial candidate, the post-fit position residual is $e_i=d_i-B_i\hat{\boldsymbol\varepsilon}$ and its normalized length is $\rho_i=(e_i^{\mathsf{T}} S_i^{-1}e_i)^{1/2}$. With $m$ the median of $\rho_i$ over all initial candidates, the next set comprises those satisfying $\rho_i\leq3m$. The updated $3m$ threshold applies to all initial candidates at each iteration, so a source excluded from one fit can qualify for a later fit. The iteration ends when the selected set of sources matches a set from any earlier iteration. Let $K$ denote the final set of selected sources. The residual variance per degree of freedom is $u^2=\sum_{i\in K}\rho_i^2/(2|K|-3)$. The covariance of the fitted orientation is $(\sum_{i\in K}B_i^{\mathsf{T}} S_i^{-1}B_i)^{-1}\max[u^2,m^2/(\ln 4)]$, where $m$ is the median normalized residual over all initial candidates in the final iteration \citep[Eqs.~(E.22)--(E.24)]{GaiaCRF3}.

\section{Radio astrometry of the bright-star candidates}\label{app:catalog}

Table~\ref{tab:stars} shows the first 25 of 112 records for the 86 stars in the initial fits. Each radio position occupies a separate row. A separately adopted proper motion appears only once, alongside the eligible position closest to its reference epoch when possible.

This appendix describes the selection of radio measurements, the reconstruction of absolute positions, and the treatment of uncertainties and correlations. For binaries and stars with circumstellar masers, we also examine how the positions and motions traced by the radio emission relate to those measured by Gaia. Each subsection includes notes on individual stars where the adopted treatment requires further explanation.

\subsection{Selection of measurements and epochs}

If a radio position is available at only one epoch, it is used in the frame connection. For stars with positions at several epochs, each usable position enters the fit separately and is compared with the Gaia prediction for that epoch.

Only one reduction of a given observation enters the fit. For the January 2020 positions of AR~Lac, CoKu~HP~Tau~G2, and SZ~Psc, we adopt the solutions based on the P2 calibrators \citep{Lunz2023}. For AR~Lac and HD~199178, the fit also includes the independent November 2020 positions and multi-epoch parallaxes and proper motions from the solutions of \citet{Chen2023} relative to J2153+4322 and J2040+4527, respectively.

Several VLBI studies report positions at individual epochs but no barycentric position at the mean epoch \citep{Kounkel2017,Galli2018,OrtizLeon2017}. In these cases, we adopt the barycentric positions and uncertainties derived by \citet{Lindegren2020}.

The epoch in Table~\ref{tab:stars} applies only to the position. For example, the row for \object{$\sigma^2$~CrB} pairs the position at J2020.01416 \citep{Lunz2023} with the proper motion at J2016 \citep{Lunz2024}.

A published solution may contribute only a subset of its parameters if reliable uncertainties are unavailable for the others.

\emph{\object{HD~226868}.} For this binary, also known as Cyg~X-1, the fit includes all five parameters of the J1991.2498 solution \citep{Lestrade1999,Lindegren2020}. Because the total uncertainty of the J2009.5700 position could not be established, we use only the parallax and proper motion from the later clockwise-orbit solution \citep[Table~2]{Reid2011}.

\subsection{Reconstruction of absolute radio positions}

Phase referencing measures a star's position relative to a calibrator. The absolute position depends on the origin and coordinate convention of each reported offset. In some cases, the origin was ambiguous or the compiled coordinates disagreed with the published offsets. Some discrepancies in right ascension were consistent with interpreting a coordinate difference $\Delta\alpha$ as an eastward offset $\Delta\alpha\cos\delta$.

When a calibrator position is updated, the stellar position is adjusted to preserve the measured offsets in right ascension and declination. The calibrator coordinates come from ICRF3 S/X whenever possible, with ICRF3 K and the Radio Fundamental Catalogue (RFC) 2018b used for the historical positions of \mbox{Haro~1-6} and S~Per, respectively. For most historical positions requiring correction, we subtract the shifts in Table~E.1 of \citet{Lunz2023} from the stellar coordinates. The tabulated shifts are the original calibrator coordinates minus the adopted values, with $\Delta\alpha$ given as a coordinate angle.

For six stars, the original studies provide the required calibrator coordinates or shifts. The positions of V1229~Ori, $\theta^1$~Ori~E, Brun~656, and HD~294300 are transformed to ICRF3 S/X using the RFC~2025b calibrator coordinates of \citet{Dzib2026}. For V479~Sct and YY~Men, the shifts reported by \citet{Lunz2024} are applied to the 2020 positions.

Two stars required further checks on the reference points of the original observations.

\emph{\object{W~40~IRS~5}.} The Very Long Baseline Array (VLBA) observing schedules and Table~2 of \citet{OrtizLeon2017Serpens} identify J1834$-$0301 as the primary calibrator. We use its scheduled coordinates to correct the J2014.95 position in \citet{Lindegren2020} to ICRF3 S/X.

\emph{\object{S~Crt}.} The two offsets reported by \citet{Nakagawa2008} have different origins. Starting from the tracking center, we add the offset of the reference maser spot and then that of the kinematic center relative to the spot. The second offset is assumed to apply at the first observing epoch, J2005.7988. The reconstructed position retains annual parallax and includes the correction for calibrator J1147$-$0724 \citep{Lunz2023}. S~Crt was the second star rejected in both the Gaia DR2 analysis of \citet{Lindegren2020} and the DR3 analysis of \citet{Zhang2025}. At the time of rejection, $Q_i/n_i$ was approximately $1.2\times10^5$ and $1.7\times10^5$, respectively. In our initial fits, we replaced the compiled coordinates \citep{Zhang2025} with the reconstructed position, keeping all other inputs and weights fixed. This reduced $Q_i/n_i$ for S~Crt from $1.7\times10^5$ to 1.58 in DR3 and from $2.2\times10^5$ to 4.45 in DR4. Both final solutions retain S~Crt as an additional well-constrained link between the optical and radio reference frames.

\subsection{Uncertainties and correlations}

Some studies quote only the uncertainty of the fit relative to the calibrator, whereas others include the calibrator position uncertainty. In several cases the published standard errors are consistent with a linear sum of the two contributions. Following \citet{Lunz2023,Lunz2024} and \citet{Zhang2024,Zhang2025}, we assume that the errors in the fitted position of the star relative to its calibrator are independent of the errors in the calibrator coordinates. The calibrator covariance is projected onto the tangent plane at the star and added only once to the relative position covariance.

For four stars, the relative position uncertainties come from image fits or phase-referencing plots. At both epochs of \object{AR~Mon}, the image-fitting uncertainties of \citet{Zhang2026} are combined with the ICRF3 S/X covariance of J0724$-$0715. For the 2021 positions of RZ~Cas, SZ~Psc, and HD~179094 \citep{Zhang2025}, the estimates rely on the per-epoch uncertainties in the archived plots \citep{Zhang2025Zenodo}. The published coordinates of HD~179094 are retained. RFC~2024d is used only to propagate the position uncertainty of J1903+5130.

Calibrator structure can displace the phase reference point from the catalog position determined from group delays. In conventional multi-epoch phase-referencing solutions, a term of 0.21~mas is added in quadrature to both $\sigma_{\alpha *}$ and $\sigma_\delta$ to account for unknown offsets \citep[Eqs.~(10) and (11)]{Lunz2023}. This affects 32 positions in the initial DR3 fit and 31 in DR4.

\emph{\object{IM~Peg}.} In this case, the offset of the phase reference point from the catalog position can be determined explicitly. All 35 VLBI observations from 1997 to 2005 used the brightness peak of component C1 of 3C~454.3 as the reference point \citep{Ratner2012}. Subtracting the C1 coordinates \citep[Table~5, solution~4]{Bartel2012} from the ICRF3 S/X coordinates of 3C~454.3 gives $\Delta\alpha=-0.2577$~mas and $\Delta\delta=-0.4005$~mas. This offset is applied to the fitted position of the binary's center of mass at J2005.0869 \citep{Bartel2015}. We approximate the change in covariance by replacing only the fixed C1 position variances with the ICRF3 catalog covariance. Because the C1 offset is corrected explicitly, the 0.21~mas term is omitted at this epoch.

Reconstructing a covariance matrix requires standard errors and correlations for the same astrometric solution. For the nine astrometric solutions at J2023.25 \citep{Zhang2026}, a comparison with the individual epoch uncertainties in the archived plots \citep{Zhang2025Zenodo} suggests that the standard errors of the relative positions and the primary calibrator coordinates were added linearly rather than in quadrature. To reverse this apparent linear addition, we subtract the catalog standard error of the primary calibrator from the archived position standard error in each coordinate.

We assume that the published correlations refer to the relative solutions. These correlations, the recovered position uncertainties, and the archived parallax and proper motion uncertainties define the covariance matrix of each relative solution. The projected covariance of the primary calibrator is then added to its position block.

Within each radio solution, known correlations are retained and unspecified ones are set to zero. Errors are assumed uncorrelated between stars and between radio and Gaia measurements of the same star. Separate radio solutions are treated as uncorrelated, an approximation when they share observations.

\emph{\object{V410~Tau}.} The fit includes the barycentric position at J2015.76 \citep{Galli2018,Lindegren2020,Lunz2023} and the single-epoch position at J2020.01546 \citep[Table~E.3]{Lunz2023}. The latter observation also enters the long-baseline solution that supplies the parallax and proper motion at J2016.18390 \citep[Table~A.1]{Lunz2024}.

\subsection{Binary stars and circumstellar masers}

A displacement of the radio source from the optical photocenter can affect the inferred frame orientation, while relative motion can affect the spin.

\paragraph*{Binary stars.} Where available, the orbital solution relates the position of the radio-emitting component to the optical photocenter. For UX~Ari, HD~283447, and DoAr~51, the photocenter offsets are added to the Aa positions and the corresponding variances are summed \citep{Lunz2023}. For other systems, the choice of proper motion depends on the components traced by the optical and radio observations and the availability of component-specific astrometry.

\emph{\object{V1201~Tau}.} \citet{Galli2018} detected component B at six of eight epochs and A at only two. The fit uses the proper motion of B, the only component with an astrometric solution in their Table~5.

\emph{\object{$\theta^1$~Ori~A}.} The eclipsing binary $\mathrm{A}_{1,3}$ is optically brighter than the radio-emitting tertiary $\mathrm{A}_2$ \citep{Costero2026}. To obtain the proper motion of $\mathrm{A}_{1,3}$ for comparison with Gaia, we subtract the motion of $\mathrm{A}_2$ relative to $\mathrm{A}_{1,3}$ \citep{Costero2026} from the absolute VLBA proper motion of $\mathrm{A}_2$ \citep{Dzib2026}.

\emph{\object{AB~Dor}.}  Component A dominates the optical light, so the DR3 five-parameter solution is expected to trace its mean motion. We therefore add the projected orbital motion of A over the DR3 observing window to the systemic proper motion using the joint VLBI, Hipparcos, and near-infrared solution of \citet[Table~4]{Azulay2017}. In DR4, \texttt{astrometry\_origin} identifies an orbital solution, so the published proper motion of the A/C barycenter is used. The two proper motions carry different weights in the fits because their uncertainties differ.

\paragraph*{Circumstellar masers.} The proper motion of a maser spot includes the systemic motion of the star and the internal motion of the gas within the envelope. The systemic proper motion is therefore adopted whenever available.

\emph{\object{T~Lep}.} The position is omitted because the absolute coordinates of the reference maser spot are uncertain. The measured parallax is retained. Subtracting the internal motion of spot~57 from its absolute proper motion gives the systemic proper motion \citep{Nakagawa2014}. The published uncertainties are retained for both components of the systemic proper motion.

\emph{\object{RW~Lep}.} Of the two maser spots with absolute proper motions \citep[Table~5.2]{Kamezaki2015}, spot~8 at $v_{\mathrm{LSR}}=-63.0$~km~s$^{-1}$ has smaller formal uncertainties in both coordinates. Its proper motion serves as an estimate of the stellar proper motion.

\emph{\object{UX~Cyg}.} Following \citet[Sect.~3.2 and Table~1]{Kurayama2006}, we adopt the mean proper motion of seven maser spots as an estimate of the stellar proper motion, with the standard deviation of the individual proper motions in each coordinate as the corresponding uncertainty.

Internal motions in the circumstellar envelope may affect the estimates for both RW~Lep and UX~Cyg.

\begin{sidewaystable*}
\caption{Radio astrometry, sources, and fit membership of the bright-star candidates. The complete table will be available at the CDS.}
\label{tab:stars}
\centering
\small
\setlength{\tabcolsep}{4.4pt}
\renewcommand{\arraystretch}{1.18}
\begin{tabular}{@{}*{14}{l}@{}}
\hline
Target & Position Epoch & $\alpha$ & $\delta$ &
 $\sigma_{\alpha *}$ & $\sigma_\delta$ &
 $\mu_{\alpha *}$ & $\mu_\delta$ & $\varpi$ &
 \multicolumn{3}{l}{References} & \multicolumn{2}{l@{}}{Fit Status} \\
  & (yr) & (deg) & (deg) &
 (mas) & (mas) & (mas yr$^{-1}$) &
 (mas yr$^{-1}$) & (mas) &
 Pos. & PM & $\varpi$ & DR3 & DR4 \\
\hline
$\sigma^2$ CrB & 2020.01416 & $243.668436106$ & $33.858120828$ & $0.282$ & $0.691$ & $-268.215\pm0.037$ & $-87.122\pm0.036$ & $\ldots$ & 22 & 21 & $\ldots$ & Y & Y \\
$\theta^1$ Ori A & $\ldots$ & $\ldots$ & $\ldots$ & $\ldots$ & $\ldots$ & $1.010\pm0.102$ & $0.020\pm0.112$ & $\ldots$ & $\ldots$ & 7,6 & $\ldots$ & Y & Y \\
$\theta^1$ Ori E & 2016 & $83.815723236$ & $-5.386075044$ & $0.415$ & $0.797$ & $1.410\pm0.030$ & $1.060\pm0.040$ & $\ldots$ & 7 & 7 & $\ldots$ & Y & Y \\
2MASS J16303563$-$2434188 & $\ldots$ & $\ldots$ & $\ldots$ & $\ldots$ & $\ldots$ & $-7.690\pm0.020$ & $-26.040\pm0.040$ & $\ldots$ & $\ldots$ & 33 & $\ldots$ & R & R \\
54 Cam & 2020.01358 & $120.648721430$ & $57.273297738$ & $0.300$ & $0.700$ & $\ldots$ & $\ldots$ & $\ldots$ & 22 & $\ldots$ & $\ldots$ & Y & Y \\
{}[SSC75] M 78 11 & 2015.21 & $86.688908004$ & $0.044525888$ & $0.368$ & $0.539$ & $0.010\pm0.100$ & $-0.490\pm0.080$ & $2.547\pm0.034$ & 15,22 & 15 & 15 & Y & Y \\
AR Lac & 1992.4353 & $332.170232910$ & $45.742153188$ & $0.345$ & $0.418$ & $-52.233\pm0.011$ & $47.032\pm0.013$ & $24.275\pm0.238$ & 19,20 & 21 & 21 & Y & Y \\
AR Lac & 2020.0146 & $332.169653266$ & $45.742508577$ & $0.282$ & $0.692$ & $\ldots$ & $\ldots$ & $\ldots$ & 22 & $\ldots$ & $\ldots$ & Y & Y \\
AR Lac & 2020.85858 & $332.169632913$ & $45.742524087$ & $0.097$ & $0.117$ & $-51.917\pm0.307$ & $46.767\pm0.298$ & $23.448\pm0.148$ & 5 & 5 & 5 & Y & Y \\
AR Mon & 2021.678721 & $110.201936577$ & $-5.259984310$ & $0.078$ & $0.179$ & $\ldots$ & $\ldots$ & $\ldots$ & 43 & $\ldots$ & $\ldots$ & Y & Y \\
AR Mon & 2021.804318 & $110.201936887$ & $-5.259984808$ & $0.062$ & $0.134$ & $\ldots$ & $\ldots$ & $\ldots$ & 43 & $\ldots$ & $\ldots$ & Y & Y \\
BD+40 4220 & $\ldots$ & $\ldots$ & $\ldots$ & $\ldots$ & $\ldots$ & $-1.640\pm0.980$ & $-7.160\pm1.280$ & $\ldots$ & $\ldots$ & 8 & $\ldots$ & Y & Y \\
Brun 334 & 2015.18 & $83.665666776$ & $-5.407112262$ & $0.240$ & $0.313$ & $-3.920\pm0.080$ & $-1.120\pm0.060$ & $2.500\pm0.070$ & 15,22 & 7 & 7 & Y & Y \\
Brun 334 & 2020.0156 & $83.665661456$ & $-5.407113861$ & $0.307$ & $0.739$ & $\ldots$ & $\ldots$ & $\ldots$ & 22 & $\ldots$ & $\ldots$ & Y & Y \\
Brun 656 & 2016 & $83.838825641$ & $-5.203522186$ & $0.440$ & $0.877$ & $1.730\pm0.040$ & $-0.360\pm0.130$ & $\ldots$ & 7 & 7 & $\ldots$ & R & Y \\
CoKu HP Tau G2 & 2020.01549 & $68.975720024$ & $22.903662788$ & $0.304$ & $0.722$ & $11.830\pm0.586$ & $-10.812\pm0.624$ & $\ldots$ & 22 & 21 & $\ldots$ & R & N \\
DK Dra & 2020.01362 & $183.922718144$ & $72.551058090$ & $0.308$ & $0.702$ & $\ldots$ & $\ldots$ & $\ldots$ & 22 & $\ldots$ & $\ldots$ & Y & Y \\
DM UMa & 2023.25 & $163.930935703$ & $60.469318026$ & $0.255$ & $0.265$ & $-37.848\pm0.050$ & $-7.598\pm0.054$ & $5.473\pm0.075$ & 44$^{\dagger}$ & 44$^{\dagger}$ & 44$^{\dagger}$ & Y & Y \\
DoAr 51 & 2020.01429 & $248.049122547$ & $-24.672801426$ & $0.327$ & $0.820$ & $\ldots$ & $\ldots$ & $\ldots$ & 22 & $\ldots$ & $\ldots$ & Y & Y \\
EI Eri & 2023.25 & $62.420635951$ & $-7.892147599$ & $0.163$ & $0.269$ & $36.433\pm0.097$ & $111.925\pm0.109$ & $\ldots$ & 44$^{\dagger}$ & 44$^{\dagger}$ & $\ldots$ & R & R \\
FF Aqr & 2023.25 & $330.151974896$ & $-2.740863883$ & $0.089$ & $0.154$ & $32.774\pm0.043$ & $-11.826\pm0.061$ & $4.564\pm0.072$ & 44$^{\dagger}$ & 44$^{\dagger}$ & 44$^{\dagger}$ & R & R \\
FF UMa & 2023.25 & $143.443663188$ & $62.827705145$ & $0.100$ & $0.102$ & $-20.057\pm0.073$ & $-22.157\pm0.072$ & $8.470\pm0.098$ & 44$^{\dagger}$ & 44$^{\dagger}$ & 44$^{\dagger}$ & R & Y \\
FV Boo & $\ldots$ & $\ldots$ & $\ldots$ & $\ldots$ & $\ldots$ & $6.810\pm0.140$ & $1.010\pm0.120$ & $\ldots$ & $\ldots$ & 14 & $\ldots$ & R & Y \\
Haro 1-6 & 2007.99 & $246.512566741$ & $-24.393445899$ & $0.438$ & $0.614$ & $-19.680\pm0.032$ & $-27.037\pm0.034$ & $6.947\pm0.177$ & 33,22 & 21 & 21 & Y & Y \\
Haro 1-6 & 2020.01429 & $246.512495673$ & $-24.393536461$ & $0.319$ & $0.789$ & $\ldots$ & $\ldots$ & $\ldots$ & 22 & $\ldots$ & $\ldots$ & Y & Y \\
\hline
\end{tabular}
\tablefoot{The epoch refers to the radio position. A proper motion listed on the same row retains its own reference epoch. An ellipsis marks an unused measurement or reference. Position errors are standard errors, with $\sigma_{\alpha *}$ measured along the tangent plane. Proper motions and parallaxes are given with their adopted uncertainties. References are listed separately for position, proper motion, and parallax. A second position reference gives the basis for the reduction. Fit status applies to the star across all its rows. Y indicates retention in the final fit, R indicates rejection during iteration, and N indicates absence from the initial sample. For AB~Dor, the two rows correspond to DR3 and DR4, respectively. A dagger marks the nine solutions for which we used published parameter correlations. In the CDS table, blanks replace ellipses and \texttt{Corr} flags these nine solutions.}
\tablebib{\looseness=-1
(1)~\citet{Asaki2010};
(2)~\citet{Azulay2017};
(3)~\citet{Bartel2012};
(4)~\citet{Bartel2015};
(5)~\citet{Chen2023};
(6)~\citet{Costero2026};
(7)~\citet{Dzib2026};
(8)~\citet{Dzib2013};
(9)~\citet{Galli2018};
(10)~\citet{Imai2012};
(11)~\citet{Kamezaki2015};
(12)~\citet{Kamezaki2014};
(13)~\citet{Kamezaki2016U};
(14)~\citet{Kamezaki2016F};
(15)~\citet{Kounkel2017};
(16)~\citet{Kurayama2006};
(17)~\citet{Kurayama2005};
(18)~\citet{Kusuno2013};
(19)~\citet{Lestrade1999};
(20)~\citet{Lindegren2020};
(21)~\citet{Lunz2024};
(22)~\citet{Lunz2023};
(23)~\citet{Melis2014};
(24)~\citet{MillerJones2013};
(25)~\citet{Min2014};
(26)~\citet{Moldon2012};
(27)~\citet{Nakagawa2016};
(28)~\citet{Nakagawa2014};
(29)~\citet{Nakagawa2008};
(30)~\citet{Nyu2011};
(31)~\citet{OrtizLeon2017Serpens};
(32)~\citet{OrtizLeon2018};
(33)~\citet{OrtizLeon2017};
(34)~\citet{Reid2011};
(35)~\citet{Sudou2019};
(36)~\citet{Torres2020};
(37)~\citet{Torres2007};
(38)~\citet{Vlemmings2007};
(39)~\citet{Vlemmings2003};
(40)~\citet{Xu2018};
(41)~\citet{Zhang2012V};
(42)~\citet{Zhang2012N};
(43)~\citet{Zhang2025};
(44)~\citet{Zhang2026}.
}
\end{sidewaystable*}

\onecolumn
\section{Sky distribution of the radio stars}\label{app:radio-sky}

\begin{figure}[htp]
\centering
\includegraphics[width=.70\linewidth]{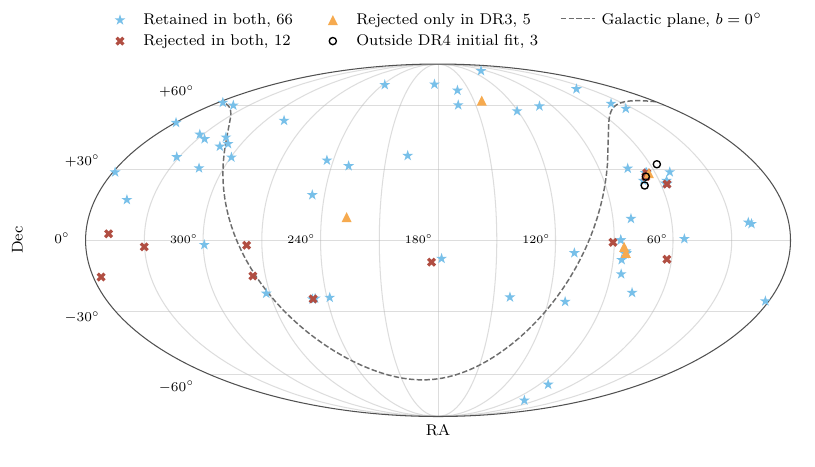}
\caption{Sky distribution of the $G<13$ radio stars in a Mollweide projection of their Gaia DR3 equatorial coordinates at J2016.0. Blue stars mark targets retained in both releases, red crosses mark targets rejected in both releases, and orange triangles mark targets rejected in DR3 and retained in DR4. Open black circles identify the three targets outside the initial DR4 fit. The dashed gray curve traces the Galactic plane at $b=0^\circ$.}\label{fig:radio-sky}
\end{figure}

Figure~\ref{fig:radio-sky} shows the 86 radio stars listed in the full version of Table~\ref{tab:stars}. Fifty-one of the 86 stars lie within $20^\circ$ of the Galactic plane. The coverage is sparse south of $\delta=-30^\circ$. Only AB~Dor and YY~Men lie at $\delta<-30^\circ$ in our sample, and both releases retain them.

Of the 83 stars entering both fits, the five with different outcomes are all rejected in DR3 and retained in DR4. Of the three stars outside the initial DR4 sample, DR3 retains two and rejects CoKu~HP~Tau~G2.

\section{Rotation and glide of the Gaia faint reference frame relative to ICRF3 S/X}\label{app:vsh-dipole}
\begin{table}[ht]
\caption{Rotation and glide components for Gaia DR3 and DR4 as a function of $\ell_{\max}$.}
\label{tab:vsh-dipole}
\centering
\small
\begin{tabular}{@{}llllllll@{}}
\hline\hline
Release & $\ell_{\max}$ &
$R_X$ & $R_Y$ & $R_Z$ &
$G_X$ & $G_Y$ & $G_Z$ \\
 & & ($\mu\mathrm{as}$) & ($\mu\mathrm{as}$) & ($\mu\mathrm{as}$) & ($\mu\mathrm{as}$) & ($\mu\mathrm{as}$) & ($\mu\mathrm{as}$) \\
\hline
\multirow{10}{*}{DR3} & 1 & $+7.0\pm4.0$ & $-24.6\pm3.9$ & $+24.6\pm3.6$ & $+22.4\pm3.8$ & $-4.8\pm3.6$ & $-4.1\pm3.9$ \\
 & 2 & $-1.0\pm4.2$ & $-22.5\pm4.1$ & $+31.5\pm3.7$ & $+30.0\pm4.1$ & $-17.2\pm3.9$ & $+3.3\pm4.2$ \\
 & 3 & $+6.4\pm4.4$ & $-23.2\pm4.1$ & $+27.2\pm3.9$ & $+15.7\pm4.2$ & $-17.5\pm3.9$ & $+7.3\pm4.3$ \\
 & 4 & $+1.1\pm4.5$ & $-18.0\pm4.3$ & $+33.7\pm4.0$ & $+12.4\pm4.4$ & $-25.6\pm4.0$ & $+11.2\pm4.4$ \\
 & 5 & $-6.6\pm4.8$ & $-8.6\pm4.3$ & $+37.6\pm4.1$ & $+0.8\pm4.6$ & $-29.0\pm4.1$ & $+15.8\pm4.5$ \\
 & 6 & $+2.0\pm4.9$ & $+6.9\pm4.5$ & $+41.2\pm4.2$ & $-10.5\pm4.7$ & $-27.1\pm4.2$ & $+17.4\pm4.8$ \\
 & 7 & $-8.6\pm5.3$ & $-5.2\pm4.6$ & $+36.9\pm4.4$ & $-0.2\pm5.0$ & $-34.4\pm4.3$ & $+10.0\pm5.0$ \\
 & 8 & $-19.3\pm5.5$ & $+5.6\pm4.8$ & $+40.9\pm4.6$ & $-4.6\pm5.2$ & $-38.3\pm4.6$ & $+14.2\pm5.2$ \\
 & 9 & $-34.0\pm5.9$ & $-15.1\pm5.0$ & $+47.4\pm4.7$ & $+7.6\pm5.4$ & $-51.8\pm4.8$ & $+2.4\pm5.4$ \\
 & 10 & $-15.0\pm6.3$ & $-6.1\pm5.3$ & $+38.6\pm4.9$ & $-11.6\pm5.7$ & $-46.3\pm5.1$ & $-0.3\pm5.8$ \\
\hline
\multirow{10}{*}{DR4} & 1 & $+6.5\pm3.4$ & $-8.6\pm3.3$ & $+41.1\pm3.0$ & $+12.8\pm3.2$ & $+3.3\pm3.0$ & $-6.3\pm3.3$ \\
 & 2 & $-3.4\pm3.6$ & $-8.8\pm3.4$ & $+47.5\pm3.1$ & $+23.5\pm3.4$ & $-8.5\pm3.2$ & $+3.1\pm3.5$ \\
 & 3 & $+3.6\pm3.7$ & $-10.5\pm3.5$ & $+39.7\pm3.2$ & $+18.2\pm3.5$ & $-7.3\pm3.3$ & $-0.4\pm3.6$ \\
 & 4 & $-0.8\pm3.7$ & $-12.0\pm3.6$ & $+40.9\pm3.3$ & $+13.2\pm3.6$ & $-9.8\pm3.3$ & $+3.9\pm3.7$ \\
 & 5 & $-19.1\pm3.9$ & $-6.9\pm3.6$ & $+47.1\pm3.4$ & $-5.6\pm3.8$ & $-14.0\pm3.4$ & $+8.5\pm3.7$ \\
 & 6 & $-12.3\pm4.0$ & $+5.4\pm3.8$ & $+50.3\pm3.5$ & $-9.2\pm3.9$ & $-7.7\pm3.5$ & $+7.5\pm3.9$ \\
 & 7 & $-15.7\pm4.2$ & $-1.7\pm3.8$ & $+48.1\pm3.6$ & $+2.5\pm4.1$ & $-8.4\pm3.6$ & $+0.5\pm4.1$ \\
 & 8 & $-24.2\pm4.4$ & $+6.5\pm4.0$ & $+51.5\pm3.7$ & $-2.6\pm4.2$ & $-10.3\pm3.7$ & $+2.1\pm4.2$ \\
 & 9 & $-28.1\pm4.7$ & $-10.4\pm4.1$ & $+45.8\pm3.8$ & $+12.0\pm4.4$ & $-11.6\pm3.9$ & $-11.7\pm4.4$ \\
 & 10 & $-12.9\pm5.0$ & $+0.5\pm4.3$ & $+40.0\pm4.0$ & $-5.2\pm4.6$ & $-11.3\pm4.1$ & $-17.9\pm4.6$ \\
\hline
\end{tabular}
\tablefoot{Each row gives the estimates and formal $1\sigma$ uncertainties from a joint fit of all harmonics through $\ell_{\max}$ to the full S/X samples of 3142 sources in DR3 and 3384 in DR4 before outlier rejection. DR3 and DR4 positions refer to J2016.0 and J2017.5, respectively. For a unit vector $\boldsymbol n$ toward the source, the degree-one displacement is $\boldsymbol R\times\boldsymbol n+\boldsymbol G- (\boldsymbol G\cdot\boldsymbol n)\boldsymbol n$. }
\end{table}

\end{appendix}
\end{document}